\documentclass[12pt]{article}
\usepackage[english]{babel}

\usepackage[nottoc,notlot,notlof]{tocbibind}
\usepackage{amssymb,mathrsfs,amsfonts}
\usepackage{amsmath, amsthm, xpatch, dsfont,ushort,sgamevar, float, framed, multirow, array, makecell, comment, url, graphicx, subcaption, mathtools, fnpct, setspace, pifont, bm, bbm,accents}
\usepackage{nicefrac, xfrac}
\usepackage{epstopdf}
\usepackage[normalem]{ulem}

\usepackage{lmodern}

\usepackage[final, babel, activate={true,nocompatibility}]{microtype}
\DeclarePairedDelimiterX{\infdivx}[2]{(}{)}{%
#1\;\delimsize\|\;#2%
}

\usepackage{lipsum}
\usepackage[utf8]{inputenc} 
\usepackage[T1]{fontenc} 
\usepackage{titlesec}
\usepackage{thmtools}

\usepackage[round,comma,authoryear,longnamesfirst,sort&compress]{natbib}
\usepackage[bottom, multiple]{footmisc}
\usepackage[top=1.25in, bottom=1.25in, left=1.25in, right=1.25in]{geometry}
\usepackage{xcolor}
\definecolor{navyblue}{rgb}{0.0, 0.13, 0.5}
\definecolor{amaranth}{rgb}{0.9, 0.17, 0.31}
\definecolor{brightpink}{rgb}{1.0, 0.0, 0.5}
\definecolor{cgreen}{rgb}{0.0, 0.42, 0.24}
\definecolor{cobalt}{rgb}{0.0, 0.28, 0.67}
\definecolor{coquelicot}{rgb}{1.0, 0.22, 0.0}
\definecolor{deepcarrotorange}{rgb}{0.91, 0.41, 0.17}
\definecolor{portlandorange}{rgb}{1.0, 0.35, 0.21}
\definecolor{burntorange}{rgb}{0.8, 0.33, 0.0}
\definecolor{dukeblue}{rgb}{0.0, 0.0, 0.61}
\definecolor{brickred}{rgb}{0.8, 0.25, 0.33}
\definecolor{brown(web)}{rgb}{0.65, 0.16, 0.16}
\definecolor{ceruleanblue}{rgb}{0.16, 0.32, 0.75}
\definecolor{sgblue}{rgb}{0.0510, 0.2039, 0.4706}
\definecolor{sgbrown}{rgb}{0.8500, 0.4200, 0.0500}

\usepackage{hyperref}
\hypersetup{
colorlinks=true,
linkcolor=black,
filecolor=black,
citecolor=black,
urlcolor=blue,
}
\usepackage[capitalize,noabbrev,nameinlink]{cleveref}

\crefformat{onlineappendix}{#2Supplementary Appendix~#1#3}
\Crefformat{onlineappendix}{#2Supplementary Appendix~#1#3}

\DeclareMathAlphabet{\mathsf}{OT1}{\sfdefault}{m}{n}
\SetMathAlphabet{\mathsf}{bold}{OT1}{\sfdefault}{b}{n}

\usepackage{enumitem}

\newcommand{\argmax}{\arg\!\max}

\renewcommand\thmcontinues[1]{Continued}

\newtheorem{claim*}{Claim}[]

\newcommand*\diff{\mathop{}\!\mathrm{d}}
\usepackage{tocloft}

\newtheorem{prop*}{Proposition}[]
\newtheorem{bprop*}{Proposition}
\newtheorem{bthm*}{Theorem}
\newtheorem{thm*}{Theorem}[]

\newtheorem{ax*}{Axiom}[]
\newtheorem{lem*}{Lemma}[]
\newtheorem{rem*}{Remark}[]
\newtheorem{asp*}{Assumption}[]
\newtheorem{cor*}{Corollary}[]
\newtheorem{pty*}{Property}[]
\newtheorem{def*}{Definition}[]
\newtheorem{cond*}{Condition}[]

\newtheorem*{propnonumber*}{Proposition}

\usepackage{caption}
\usepackage[labelfont=bf]{caption}

\usepackage{tikz}
\usepackage{pgfplots}
\usetikzlibrary{automata,positioning}
\usetikzlibrary{arrows,intersections}

\newtheorem{examplex}{Example}
\newenvironment{eg*}
{\pushQED{\qed}\examplex}
{\popQED\endexamplex}

\newcommand{\ra}{\rightarrow}

\newcommand{\ve}{\varepsilon}

\newcommand{\bP}{{\bf P}}

\newcommand{\bE}{\mathbf{E}}
\newcommand{\bVar}{\mathbf{Var}}
\newcommand{\bR}{\mathbf{R}}

\newcommand{\expo}{ \operatorname{e}}
\newcommand{\gl}{\lambda}
\newcommand{\ga}{\alpha}
\newcommand{\gb}{\beta}
\newcommand{\gd}{\delta}
\newcommand{\gs}{\sigma}

\usepackage[title,titletoc,toc]{appendix}

\renewcommand{\bibname}{References}

\renewcommand{\texttt}[1]{%
\begingroup
\ttfamily
\begingroup\lccode`~=`/\lowercase{\endgroup\def~}{/\discretionary{}{}{}}%
\begingroup\lccode`~=`[\lowercase{\endgroup\def~}{[\discretionary{}{}{}}%
\begingroup\lccode`~=`.\lowercase{\endgroup\def~}{.\discretionary{}{}{}}%
\catcode`/=\active\catcode`[=\active\catcode`.=\active
\scantokens{#1\noexpand}%
\endgroup
}

\makeatletter
\renewenvironment{proof}[1]
[\proofname]{\par\pushQED{\qed}\normalfont%
\topsep6\p@\@plus6\p@\relax
\trivlist\item[\hskip\labelsep\bfseries#1\@addpunct{.}]%
\ignorespaces}{%
\popQED\endtrivlist\@endpefalse
}
\makeatother

\pgfplotsset{compat=1.14}
\usepackage{booktabs}
\allowdisplaybreaks
\setlist{itemsep=0em}

\newcommand{\supp}{\text{supp}}

\newtheorem{thmFS}{Theorem}

\crefname{thmFS}{Theorem}{Theorems}
\Crefname{thmFS}{Theorem}{Theorems}

\crefname{thmPS}{Theorem}{Theorems}
\Crefname{thmPS}{Theorem}{Theorems}

\crefname{thmIP}{Theorem}{Theorems}
\Crefname{thmIP}{Theorem}{Theorems}

\providecommand{\D}{\Delta}

\usetikzlibrary{arrows.meta,calc}

\makeatletter
\AddToHook{cmd/appendix/before}{\def\cref@section@alias{appendix}\def\cref@subsection@alias{appendix}}
\makeatother

\title{Reputation with Frequent Actions\thanks{We thank \href{https://refine.ink/}{Refine.ink} and audiences at various seminars and conferences for helpful comments.}}
\author{Allen Vong\thanks{National University of Singapore, \href{mailto:allenv@nus.edu.sg}{\texttt{allenv@nus.edu.sg}}} \and Jiashun Yang\thanks{National University of Singapore, \href{mailto:jiashun.yang@u.nus.edu}{\texttt{jiashun.yang@u.nus.edu}}}}
\date{\today \\[0.5em] \href{https://allenvong.net/s/frequent.pdf}{(click here for latest version)}}

\begin{document}
\maketitle

\begin{abstract}
We provide a frequent-interaction foundation for \citeauthor{faingold2011reputation}'s (\citeyear{faingold2011reputation}) continuous-time reputation model. A large player, who is either a normal type that plays strategically or a commitment type that always plays a fixed, possibly mixed, action, repeatedly faces a continuum of small anonymous players in discrete time. The large player's actions are hidden but monitored through noisy public signals with finite Fisher information. We show that, as the period length shrinks, all public sequential equilibria, which may be multiple and depend on the entire public history, converge to the essentially unique equilibrium in the corresponding continuous-time model of \citet{faingold2011reputation}, which is Markovian in the public belief about the commitment type: payoffs converge uniformly over priors and equilibria, behavior in expected discounted time average, and belief processes in distribution.\medskip

\smallskip

\end{abstract}

\thispagestyle{empty}
\pagebreak
\pagenumbering{arabic}

\section{Introduction}

A reputation for commitment is valuable. The literature on reputation, pioneered by \citet{kreps1982reputation}, \citet{milgrom1982predation}, and \citet{kreps1982rational}, has shown that even slight uncertainty about a player's type can have a large effect on equilibrium outcomes in repeated games.

\citet{fudenberg1989reputation,fudenberg1992maintaining} develop the now canonical reputation framework. A long-run player, who is either a normal type who acts strategically or a commitment type who always plays a fixed, possibly mixed, action, repeatedly interacts with myopic opponents. The framework delivers sharp bounds on the patient normal type's Nash equilibrium payoffs. These bounds are, however, silent on equilibrium dynamics. The explicit construction of even one equilibrium often appears to be intractable.

\citet[hereafter, FS]{faingold2011reputation} make a breakthrough by recasting the canonical framework in continuous time. Under Brownian monitoring and suitable regularity conditions, they show that the (public sequential) equilibrium is essentially unique, with sharp predictions for the dynamics of payoffs, behavior, and beliefs. These dynamics are shown to be Markovian in the long-run player's ``reputation''---the public belief about his type---capturing reputation as an asset that a player manages.

Continuous-time repeated games idealize frequent interaction, that is, interaction in short, discrete periods. The FS predictions are therefore relevant for frequent interaction only to the extent that discrete-time equilibria with vanishingly short periods share them. \citet{faingold2020reputation} conjectures that such equilibria are described by the FS dynamics with a Brownian volatility adjusted in the spirit of \citet{sadzik2015agency}, which preserves how discrete-time signals distinguish actions, but points out difficulties in verifying whether this conjecture is true. In particular, discrete-time equilibria may be multiple, and their play may depend on the entire history rather than only on the belief, however short the periods; two histories leading to the same belief, and even giving the same payoffs, can prescribe different actions in equilibrium. It is therefore unclear whether high-frequency equilibria inherit, at least approximately, the Markovian structure of FS.

This paper provides a frequent-interaction foundation for the FS reputation model under their regularity conditions, which yield an essentially unique equilibrium. Specifically, we study a discrete-time analog of their model in which a long-run player, whom FS call the large player, repeatedly interacts with a continuum of myopic small players. The large player's actions shift the location of a public signal whose noise has a positive density with finite Fisher information. As periods shorten, the payoffs, behavior, and beliefs of all equilibria, despite their possible multiplicity and non-Markovian structure, converge to those of the Markovian equilibrium of the FS model whose Brownian volatility is adjusted for the noise's Fisher information, \`a la \citet{sadzik2015agency}. Our results therefore confirm a version of \citeauthor{faingold2020reputation}'s (\citeyear{faingold2020reputation}) conjecture.

Our first set of results concerns the normal type. \Cref{thm:payoffs} shows that, as periods shorten, the normal type's continuation payoff at each public history converges to the FS value at the belief corresponding to that history, uniformly over prior beliefs, histories, and equilibria. With shorter periods, one-period signals become too noisy for rewards and punishments conditioned on them to provide incentives at a cost the equilibrium can afford. The normal type's frequent-limit payoff therefore reflects only the incentives from the persistent effect of signals on beliefs and equals the FS value. That short periods weaken such rewards and punishments is familiar from complete-information repeated games (\citealp{fudenberg2007continuous}; \citealp{sannikov2010role}), but existing arguments start by characterizing the incentives that sustain the highest and lowest equilibrium payoffs. In our setting, doing so would require the very equilibrium constructions whose elusiveness makes the FS framework powerful. Our argument instead applies to all equilibria without describing any of them: it compares continuation payoffs with the FS value at each belief and bounds the additional incentives that such rewards and punishments can provide.

\Cref{thm:behavior} shows that, conditional on the normal type, play stays close to the FS prescription at the belief corresponding to each history except during a vanishing share of expected discounted time, uniformly over prior beliefs, histories, and equilibria. Unlike payoff convergence, behavior convergence has no familiar intuition to build on. Nor does payoff convergence alone deliver it: in a perfect-monitoring reputation model, for example, \citet{li2021equilibrium} show that equilibria with nearly the same payoffs need not prescribe similar behavior. In our setting, the current gain from a one-period deviation shrinks with the period length, so even a uniformly small payoff gap---the difference between the continuation payoff and the FS value---can affect incentives if it varies enough across signals. Our proof uses a variance argument: we show that variation across signals raises the expected square of the payoff gap, which remains uniformly small, so the variance of the payoff gap vanishes faster than the period length on average over time. Incentives beyond those supplied by the FS value therefore cannot be sustained in the frequent limit.


\Cref{thm:beliefs} shows that, conditional on the normal type, the belief processes of all discrete-time equilibria converge in distribution to the FS belief process on every fixed time horizon. \Cref{thm:behavior} alone does not deliver this, because it controls play only on average over time: at some histories, the normal type's actions can still depart from the FS prescription, so beliefs move differently than in FS. We show that such departures occupy too little time to matter. Because no single period moves the belief much, its limiting path depends only on the accumulated drift and variance of its changes, and departures that occupy little time barely affect these.

Our second set of results turns to the commitment type and the small players. \Cref{thm:commitment} shows that, conditional on the commitment type, behavior and beliefs converge to their FS counterparts, as for the normal type. Over any fixed horizon, noisy signals cannot fully separate the two types, so departures from the FS prescription, which occupy a vanishing share of expected discounted time under the normal type, also do so under the commitment type. For beliefs, reweighting the normal type's limiting belief paths by the likelihood ratio between the two types reverses the sign of the drift. \Cref{thm:commitmentpayoffs} shows that the commitment type's payoff also converges to its FS counterpart, and \cref{thm:small-player-payoffs} shows the same, conditional on either type, for all but a vanishing share of small players. Both payoff results follow from the convergence of behavior and beliefs.

Our results imply that, when interaction is frequent, an analyst can use the FS model, with its volatility adjusted for the noise's Fisher information, to forecast continuation payoffs, time-averaged play, and the evolution of beliefs from the prior belief, whichever equilibrium is played. Before closing the paper, we describe a computational procedure that lets an analyst check whether interaction is frequent enough for the FS predictions to reach a given accuracy, and we illustrate it using a product-choice game based on FS.

\paragraph{Related literature.} The literature on high-frequency complete-information repeated games largely focuses on payoffs and shows that the frequent limit depends on whether information arrives continuously or in jumps (\citealp{abreu1991information}; \citealp{fudenberg2007continuous,fudenberg2009repeated}; \citealp{sannikov2007impossibility,sannikov2010role}). When information arrives continuously, equilibrium payoffs can collapse to static Nash payoffs as periods shorten. Our signals are of this kind, and our payoff-convergence result shares the intuition of these results but, as explained, follows a different argument.

Our variance bound for behavior convergence is different from that of \citet{sugaya2023monitoring}. They show that in complete-information repeated games, incentives require on-path payoff variance, and more of it the less patient the players and the less detectable their deviations. In our setting, such a requirement does not lead to behavior convergence: the FS value itself varies across signals because signals change beliefs, and this variation supplies the reputational incentives that determine FS play. We therefore bound the variance of the payoff gap instead, to show how little additional incentive it can provide on average.


Our results complement \citet{faingold2020reputation}, who derives bounds for the normal type's equilibrium payoff in the canonical reputation framework in the frequent and patient limit. His bounds show that reputation effects---the effects of incomplete information on a patient long-run player's payoff---survive frequent interaction; we instead characterize equilibrium dynamics at a fixed discount rate.

Discrete-time foundations for continuous-time predictions have also been developed in the agency literature (\citealp{hellwig2002discrete}; \citealp{sadzik2015agency}), which establishes convergence results for optimal contracting payoffs and studies the actions and processes induced by approximating contracts as the period length shrinks. In agency, the principal commits to a contract and chooses it optimally. Our setting differs because rewards and punishments must themselves be equilibrium continuations, and continuation payoffs following the same history may differ across equilibria.

\section{Model}\label{sec:model}

Time $n=0,1,\dots$ is discrete and the horizon is infinite; the length of each period is $\Delta>0$. A large player faces a continuum of small players indexed by $i\in[0,1]$.\footnote{As we formalize momentarily, the small players are anonymous, and so it is immaterial whether they are long-lived or replaced in every period.} The large player has a private type $\xi\in\{\widehat\xi,\xi^0\}$: he is a commitment type $\widehat\xi$ with prior probability $\phi_0\in (0,1)$ and a normal type $\xi^0$ with complementary probability. The large player has discount factor $\gd=\expo^{-r\Delta}$, where $r>0$ denotes the discount rate.

In each period $n$, the players take actions independently and simultaneously. The large player chooses action $a_n\in A$ and each small player $i$ chooses action $b_n^i\in B$. The sets $A$ and $B$ are nonempty compact subsets of Euclidean spaces. We denote the aggregate distribution of the small players' actions by $\gb_n\in\Delta(B)$.\footnote{That is, for every Borel set $B' \subseteq B$, 
\begin{align*}
\gb_n(B')=\int_0^1\mathbf 1_{\{b_n^i\in B'\}}\diff i.
\end{align*}
}
The large player's payoff is $u(a_n,\gb_n)$, depending only on his action and the aggregate small-player action distribution. Each small player $i$'s payoff is $v(a_n,b_n^i,\gb_n)$, depending on the large player's action, her own action, as well as the aggregate small-player action distribution. The functions $u:A\times\Delta(B)\to\bR$ and $v:A\times B\times\Delta(B)\to\bR$ are continuous; we extend them to allow for mixed actions in the usual way. Throughout, $\Delta(A)$ and $\Delta(B)$ carry the weak topology, metrized by the Prokhorov metric.

In each period $n$, the players observe the realization of a public randomization device---an independent uniform random variable on $[0,1]$---before taking actions. The large player's action $a_n$ is hidden from the small players, monitored through a noisy public signal
\begin{align}\label{eq:signal}
x_n=\mu(a_n,\gb_n)\Delta+s(\gb_n)\sqrt\Delta z_n,
\end{align}
where the functions $\mu:A\times\Delta(B)\to\bR$ and $s:\Delta(B)\to\bR_{++}$ are continuous, and the noise terms $(z_n)_{n\ge0}$ are i.i.d.\ with density $f$ on $\bR$, independently of the large player's type and the public randomization device. We extend $\mu$ to mixed actions in the usual way. The assumption that the volatility term $s$ is independent of the large player's actions corresponds to the standard full support assumption, as in FS.\footnote{If the large player's action affected the volatility, a deviation would change the distribution of each one-period signal by an amount that does not vanish as periods shorten, so over a short interval of calendar time the many signals would reveal a persistent deviation with high probability. This is the discrete-time counterpart of a diffusion's quadratic variation revealing its variance rate, and it can change the frequent-interaction limit substantially (\citealp{fudenberg2007continuous,fudenberg2009repeated}).} The small players' aggregate action distribution $\gb_n$ is public, but no individual small player's action is observed. In this sense, the small players are anonymous. As is customary, throughout, we suppress the notation of public randomization outcomes; each history below includes the current outcome. Because $a_n$ is hidden, $v(a_n,b_n^i,\gb_n)$ represents a small player's expected payoff conditional on the action profile.

The density $f$ is positive and absolutely continuous, and its Fisher information $I(f):=\int (f')^2/f$ is finite. Examples of densities satisfying these properties include those of the normal distribution, the logistic distribution, the Student $t$ distribution, and the Laplace distribution. The positivity of $f$ ensures that a single signal cannot perfectly reveal the large player's action. Finite Fisher information controls how much the signal distribution changes under the small location shifts generated by short deviations. Our assumptions do not require the cumulative signal $\sum_{n<\lfloor t/\D\rfloor}x_n$ to have a Brownian limit as $\D\to0$. For example, they hold under standard Cauchy noise, which has Fisher information $1/2$ but infinite variance, so no such limit exists.


We follow FS and use public sequential equilibrium as our solution concept.\footnote{Restricting attention to public strategies is without loss of generality, as in FS. Given the public history, the normal type's past actions affect neither future signals nor the small players' beliefs, so his continuation problem does not depend on them. Replacing his strategy with the distribution of his action given the public history therefore yields a public sequential equilibrium with the same payoffs, beliefs, and distribution of public histories. Our results on behavior apply to this distribution, which is all that signals and small players respond to.} To define it, we first specify histories and strategies. Let $h_n:=(x_0,\dots,x_{n-1})$ denote the period-$n$ public history for each $n = 1,\dots$, and let $h_0 := \varnothing$. As in FS, we have omitted, without loss of generality, past aggregate small-player action distributions in the public histories.\footnote{To elaborate, note that given a strategy profile, the prescribed aggregates are determined recursively by public signals, public randomization outcomes, and strategies. Any aggregate that is inconsistent with equilibrium requires departures by a positive mass of small players and cannot arise from a unilateral deviation; this simplification therefore preserves equilibrium outcomes. Of course, to describe an equilibrium in the game with full public histories, we must also specify beliefs and sequentially rational continuation play after an unexpected aggregate action: we can treat the unexpected aggregate itself as uninformative about type, update beliefs from the public signal using the actual aggregate, and continue with an equilibrium at the resulting belief.} Unless there is risk of ambiguity, we refer to a public history as a history.

The normal type's strategy prescribes a possibly mixed action $\gs^L_n(h_n)\in\Delta(A)$ at this history, whereas the commitment type plays some fixed mixed action $\widehat\ga\in\Delta(A)$ regardless of the history. Each small player $i$'s strategy prescribes a pure action $\gs^i_n(h_n)\in B$.\footnote{This restriction to pure strategies for small players entails no loss of generality. Because small players are identical and anonymous, any equilibrium aggregate distribution can be implemented by assigning pure actions across players in the required proportions.} We require $h_n\mapsto\gs^L_n(h_n)$ to be Borel measurable and $(i,h_n)\mapsto\gs^i_n(h_n)$ to be jointly measurable with respect to the Lebesgue sets of players and the Borel sets of histories. Denote a strategy profile by $\gs:=(\gs^L_n,(\gs^i_n)_{i\in[0,1]})_{n=0}^\infty$. Let $\gs^{-L}$ denote the strategy profile consisting of all players' strategies except the large player's, and let $\gs^{-i}$ denote the strategy profile consisting of all players' strategies except small player $i$'s. Because each small player's action is negligible relative to the aggregate, she plays a myopic best response in equilibrium.

Let $\phi_n$ denote the public belief of the large player being a commitment type given history $h_n$. It will be convenient to work with the corresponding log-odds, defined by
\begin{align*}
\gl_n=\log \frac{\phi_n}{1-\phi_n}.
\end{align*}
When it is convenient, we drop the subscript $n$ and simply write $\phi$ and $\gl$. Given log-odds $\gl$, we sometimes use $\phi(\gl)$ to denote the corresponding probability of commitment type. Similarly, given $\phi$, we sometimes write the corresponding log-odds as $\gl(\phi)$. When there is no risk of ambiguity, we refer to both $\phi$ and $\gl$ as the belief.

\begin{def*}
A \emph{public sequential equilibrium} consists of a strategy profile $\gs$ and a belief process $(\gl_n)_{n=0}^\infty$ consistent with Bayes' rule such that the following conditions hold after every history $h_n$. The normal type's prescribed continuation strategy solves
\begin{align*}
\max_{\tau}\;
\bE_{(\tau,\gs^{-L})}\!\left[
(1-\gd)\sum_{k=n}^\infty\gd^{k-n}u(a_k,\gb_k)
\,\middle|\,\xi=\xi^0,h_n
\right],
\end{align*}
where $\tau$ ranges over his continuation strategies from $h_n$ onward. Each small player $i$'s current strategy prescribes an action in
\begin{align*}
\argmax_{b^i\in B}\;
\bE_{\gs^{-i}} [v(a_n,b^i,\gb_n)\mid h_n].
\end{align*}
\end{def*}

Public sequential equilibrium has a recursive structure. In any such equilibrium, after any public history, continuation play also constitutes a public sequential equilibrium with the current public type belief treated as its prior belief. Hereafter, we refer to a public sequential equilibrium simply as an equilibrium. 

\begin{bthm*}\label{thm:existence}
For every $\D>0$ and $\gl \in \bR$, an equilibrium exists.
\end{bthm*}

\cref{thm:existence} ensures that our convergence results are not vacuous: we can pick an equilibrium along every sequence of vanishing period lengths. The proof of \cref{thm:existence} is a routine extension of the recursive iteration of \citet{abreu1990toward} to our setting with persistent incomplete information about the large player's type: the recursive limit is an equilibrium correspondence that assigns a set of equilibrium payoffs to each belief. The proof uses public randomization to deliver the necessary expected continuation payoffs. Public randomization can be dispensed with if the normal type has finitely many actions, because then the atomless public signal can replace the randomization under each possible action.

\section{The continuous-time benchmark}\label{sec:FSbenchmark}

In this section, we state our target continuous-time benchmark and its equilibrium characterization. This target is the FS reputation model that admits an essentially unique equilibrium, and in which the volatility of the Brownian monitoring structure is suitably scaled, inspired by \citet[Lemma 1]{sadzik2015agency}, to ensure that the continuous-time benchmark preserves how signals distinguish actions as the period length shrinks. Specifically, time is indexed by $t\ge0$, and the cumulative public signal, here denoted by $X_t$, follows the Brownian process
\begin{align}\label{eq:brownian}
\diff X_t
=\mu(a_t,\gb_t)\diff t
+\frac{s(\gb_t)}{\sqrt{I(f)}}\diff Z_t
\end{align}
where $(Z_t)_{t \ge 0}$ is a standard Brownian motion.
Define the standardized drift and the drift gap between the large player's types by
\begin{align}
m(a,\gb)
&:=\frac{\mu(a,\gb)}{s(\gb)/\sqrt{I(f)}},
&
\theta(\ga,\gb)
&:=m(\widehat\ga,\gb)-m(\ga,\gb),
\label{eq:theta}
\end{align}
where $m(\ga,\gb):=\int_A m(a,\gb) \ga(\diff a)$. As usual in continuous time, this linear extension for mixed actions, like the others in this benchmark, is a convention: independent draws at every instant need not form a jointly measurable action process, so payoffs and drift cannot simply be integrated over time. Finally, as in FS, we assume that the maps $(a,\gb)\mapsto u(a,\gb)$, $(a,\gb)\mapsto\mu(a,\gb)$, and $\gb\mapsto s(\gb)$ are Lipschitz continuous.

In the rest of this section, we revisit the equilibrium characterization of FS. The characterization rests on \cref{def:aux} and \cref{ass:FSconditions} below.

\begin{def*}[Auxiliary equilibrium]\label{def:aux}
For belief $\gl\in \overline \bR$ and weight $\zeta\in\bR$, an action profile $(\ga,\gb)\in\Delta(A)\times\Delta(B)$ is an \emph{auxiliary equilibrium} if:
\begin{enumerate}[label=\textnormal{(\alph*)}]\itemsep0em
\item Given $\gl$ and $\ga$,
\begin{align*}
\operatorname{supp}(\gb)
\subseteq
\argmax_{b\in B}
\bigl[
\phi(\gl)v(\widehat\ga,b,\gb)
+(1-\phi(\gl))v(\ga,b,\gb)
\bigr].
\end{align*}
\item Given $\gb$,
\begin{align*}
\ga\in\argmax_{\ga'\in\Delta(A)}
\int_A
\bigl[u(a,\gb)+\zeta\theta(\ga,\gb)m(a,\gb)\bigr]
\,\ga'(\diff a).
\end{align*}
\end{enumerate}
\end{def*}

The auxiliary game is a reduced-form static game that captures the normal type's concern for reputation. Small players evaluate their actions using belief $\gl$: they face commitment play $\widehat\ga$ with probability $\phi(\gl)$ and normal-type play $\ga$ otherwise. Condition (a) requires that each action $b$ in the support of the aggregate $\gb$ is a best response of each small player given $\gb$. Condition (b) states that the normal type values both his flow payoff and the effect of his action on reputation. The term $\theta(\ga,\gb)$ determines how signals move the public belief under expected play, while $m(a,\gb)$ captures how his chosen action shifts the signal's drift. When considering a deviation, he takes $\theta(\ga,\gb)$ as fixed because small players continue to interpret signals using the prescribed normal-type play $\ga$. The weight $\zeta$ quantifies his concern about the resulting effect on his reputation and can be negative.

For every belief $\gl$ and weight $\zeta$, let $\psi(\gl,\zeta)$ denote an auxiliary equilibrium.

\begin{asp*}[FS regularity conditions]\label{ass:FSconditions}
The following hold.
\begin{enumerate}[label=\textnormal{(\alph*)}]\itemsep0em
\item \emph{Distinguishability.} For every belief $\gl \in \overline \bR$ and every auxiliary equilibrium $(\ga,\gb)$ given belief $\gl$ and weight $0$, $\mu(\ga,\gb)\ne\mu(\widehat\ga,\gb)$.
\item \emph{Auxiliary regularity.} Either of the following holds:
\begin{enumerate}[label=\textnormal{(\roman*)}]\itemsep0em
\item For every belief $\gl$ and weight $\zeta$, there is a unique auxiliary equilibrium and the map $(\phi, \zeta) \mapsto \psi(\gl(\phi),\zeta)$ is Lipschitz continuous on every bounded subset of $[0,1]\times\bR$. In the equilibrium, almost every small player takes the same action.
\item The requirements in (i) hold for $\zeta\ge0$, and the map $\gl\mapsto u(\psi(\gl,0))$ is nondecreasing.
\end{enumerate}
\end{enumerate}
\end{asp*}

Section 6.2 of FS provides sufficient conditions on the primitives that ensure the uniqueness of the auxiliary equilibrium required by \cref{ass:FSconditions}; the product-choice game in \cref{sec:implications}, based on their example, satisfies them.

The following theorem gives the FS characterization. FS express the following dynamics using the probability $\phi$ as the state variable, whereas we use the log-odds. The two are equivalent, but log-odds make Bayes' rule additive and give the dynamics cleaner expressions.

\begin{thmFS}\label{thm:benchmark}
Suppose that \cref{ass:FSconditions} holds. An equilibrium exists, and all equilibria yield the same outcome, which is Markovian in the public belief $\gl$. In any equilibrium, the normal type's continuation payoff is a bounded and twice continuously differentiable function $V: \bR \ra \bR$ with $V'(\gl)\to0$ as $\gl\to\pm\infty$, and $V$ is nondecreasing if part (b)(ii) of \cref{ass:FSconditions} holds. The auxiliary equilibrium $\psi_{\gl,V}:=\psi(\gl,V'(\gl)/r)$ with belief $\gl$ and weight $V'(\gl)/r$ is therefore unique, and $V$ satisfies the Hamilton-Jacobi-Bellman equation
\begin{align}
rV(\gl)
=r u(\psi_{\gl,V})
+\frac12\theta(\psi_{\gl,V})^2
(V''(\gl)-V'(\gl) ).
\label{eq:FSvalue}
\end{align}
The action profile at time $t$ is $\psi_{\gl_t,V}$ for almost every $t$, almost surely. Finally, conditional on the normal type, the belief satisfies the stochastic differential equation
\begin{align}
\diff\gl_t
=-\frac12\theta(\psi_{\gl_t,V})^2\diff t
+\theta(\psi_{\gl_t,V}) \diff Z_t.
\label{eq:FSbelief}
\end{align}
\end{thmFS}

We call $\psi_{\gl,V}$ the FS prescription at belief $\gl$. As in FS, who work with the probability $\phi\in[0,1]$, the FS prescription extends continuously to $\gl=\pm\infty$, with weight $V'(\pm\infty):=0$.

\Cref{thm:benchmark} describes outcomes conditional on the normal type, the focus of the reputation literature. We also study outcomes conditional on the commitment type, which FS do not report. Under the commitment type, the signal \eqref{eq:brownian} has drift $\mu(\widehat\ga,\gb_t)$ and is driven by a standard Brownian motion $\widehat Z$. Since $Z$ is the signal net of its drift under the normal type's prescribed action, in units of the volatility, it satisfies $Z_t=\widehat Z_t+\int_0^t\theta(\psi_{\gl_s,V})\diff s$. Substituting into \eqref{eq:FSbelief} gives the belief process conditional on the commitment type:
\begin{align}
\diff\gl_t
=\frac12\theta(\psi_{\gl_t,V})^2\diff t
+\theta(\psi_{\gl_t,V})\diff\widehat Z_t.
\label{eq:FSbelief1}
\end{align}
The normal type's value $V$ still matters: through his prescribed action, it shapes both the small players' actions and the drift gap that drives beliefs. The commitment type is nonstrategic, so his payoff does not affect play. His continuation payoff at a history $h_t$ in the equilibrium is
\begin{align*}
\bE\!\left[\int_0^\infty r\expo^{-rs}u(\widehat\ga,\gb_{t+s})\diff s \,\middle|\, h_t,\widehat\xi\right]\!,
\end{align*}
where $\gb_{t+s}$ is the small players' aggregate action in $\psi_{\gl_{t+s},V}$ and beliefs follow \eqref{eq:FSbelief1}. The small players' continuation payoffs can likewise be computed from equilibrium play.

We next return to our discrete-time model and show that, as $\D\to0$, its equilibrium payoffs, behavior, and beliefs converge to those of this benchmark. \Cref{sec:payoffs,sec:behavior,sec:beliefs} cover the normal type, and \cref{sec:commitment,sec:small} the commitment type and the small players. \Cref{sec:implications} discusses how the FS model should be calibrated and how frequent interaction must be for its predictions to be accurate.

Our results can be read in reverse. Take an FS model satisfying \cref{ass:FSconditions}, with signal $\diff X_t=\mu^{\mathrm{FS}}(a_t,\gb_t)\diff t+s^{\mathrm{FS}}(\gb_t)\diff Z_t$, where $\mu^{\mathrm{FS}}$ and $s^{\mathrm{FS}}>0$ are Lipschitz continuous. Any positive noise density $f$ with finite Fisher information yields a discrete-time foundation for it: set $\mu=\mu^{\mathrm{FS}}$ and $s(\gb)=s^{\mathrm{FS}}(\gb)\sqrt{I(f)}$ in \eqref{eq:signal}. The FS model therefore has a continuum of discrete-time foundations, all with the same limiting payoffs, behavior, and beliefs.

\section{Payoffs}
\label{sec:payoffs}

In this section, we show that, as periods shorten, the normal type's equilibrium payoff at each belief converges to the FS value at that belief, uniformly over beliefs and equilibria. Let $\mathcal E_\D(\gl)$ denote the set of his equilibrium payoffs given period length $\Delta$ and belief $\gl$.

\begin{thm*}\label{thm:payoffs}
Suppose that \cref{ass:FSconditions} holds, and let $V$ be the normal type's value function in \cref{thm:benchmark}. Then
\begin{align*}
\lim_{\D\to0}\sup_{\gl\in\bR}\sup_{w\in\mathcal E_\D(\gl)}
|w-V(\gl)|=0.
\end{align*}
\end{thm*}

Since every equilibrium continuation is an equilibrium at its current belief, \cref{thm:payoffs} implies that the normal type's continuation payoff at each public history converges to the FS value at the belief corresponding to that history, uniformly over prior beliefs, histories, and equilibria. This holds even though discrete-time equilibria may be multiple and non-Markovian at every positive period length.


We now sketch the proof of \cref{thm:payoffs}, focusing on the upper bound; a symmetric argument gives the lower bound. Let
\begin{align*}
M_\D
:=\sup_{\gl\in\bR}\sup_{w\in\mathcal E_\D(\gl)}
(w-V(\gl))
\end{align*}
be the largest excess of equilibrium payoffs over $V$. We show that
\begin{align}\label{eq:limMk}
\limsup_{\D\to0}M_\D\le0.
\end{align}
For each $\D$, choose an equilibrium and a history $h_\D$, with belief $\gl_\D$, at which the normal type's continuation payoff $w_\D$ satisfies
\begin{align}\label{eq:wDelta}
w_\D\ge V(\gl_\D)+M_\D-\D^2.
\end{align}
Let $(\ga,\gb)$ be the action profile prescribed at $h_\D$, and let $\gamma(y)$ be his continuation payoff after signal $y$. Since $\gamma(y)$ is an equilibrium payoff at the updated belief $\gl'_\D(y)$, it is at most $V(\gl'_\D(y))+M_\D$, so $\gamma(y)=V(\gl'_\D(y))+M_\D-\ell_\D(y)$ for some loss $\ell_\D(y)\ge0$.

We first show that the equilibrium can afford only an expected loss of order $\D$: $\bE[\ell_\D(y)\mid\xi^0,h_\D]=O(\D)$,\footnote{For $\rho_\D$ and $\nu_\D>0$, we write $\rho_\D=O(\nu_\D)$ if there exist $K>0$ and $\overline\D>0$ such that $|\rho_\D|\le K\nu_\D$ for all $\D\in(0,\overline\D)$, and $\rho_\D=o(\nu_\D)$ if $\lim_{\D\to0}\rho_\D/\nu_\D=0$. When $\rho_\D$ and $\nu_\D$ depend on other variables, these statements are uniform if $K$ and $\overline\D$, or the convergence, do not depend on those variables.} where the expectation is over the current signal $y$ under prescribed play, conditional on the normal type and the history $h_\D$. Since each period has length $\D$, the current-period surplus $(1-\gd)[u(\ga,\gb)-V(\gl_\D)]$ and the expected change in $V$ from belief updating, $\gd\bE[V(\gl'_\D(y))-V(\gl_\D)\mid\xi^0,h_\D]$, are both $O(\D)$. An expected loss of order larger than $\D$ would not be offset by these terms and would push $w_\D$ more than $\D^2$ below $V(\gl_\D)+M_\D$, contradicting \eqref{eq:wDelta}.

We next show that a normal-type deviation barely changes the expected loss:
\begin{align}\label{eq:smalloD}
\sup_{\widetilde a\in A}
\left|\bE_{\widetilde a}[\ell_\D\mid\xi^0,h_\D]-\bE[\ell_\D\mid\xi^0,h_\D]\right|=o(\D),
\end{align}
where $\bE_{\widetilde a}$ is the expectation when the normal type deviates to $\widetilde a$ at $h_\D$. Intuitively, a deviation affects the expected loss only by changing how likely each signal is. Because the noise has finite Fisher information, a deviation within a short period barely changes the likelihood of most signals, so on these signals it changes the expected loss by only a small fraction of its value, which the first step bounds by $O(\D)$. The remaining signals are rare enough that, since the loss is bounded, they change the expected loss by only $o(\D)$.


Hence, when $\D$ is small, the normal type's incentives at $h_\D$ come almost entirely from $V(\gl'_\D(\cdot))$ in the continuation payoff $\gamma(\cdot)$, since $M_\D$ is a constant and, by \eqref{eq:smalloD}, $\ell_\D$ changes the value of a deviation by only $o(\D)$. Within a period, a deviation changes the expected value of $V(\gl'_\D(\cdot))$ by approximately $V'(\gl_\D)$ times its effect on the expected belief update. The current action profile is therefore an auxiliary equilibrium at belief $\gl_\D$ and weight $V'(\gl_\D)/r$, up to an $o(1)$ error in the normal type's incentive condition. By compactness of $\Delta(A)\times\Delta(B)$ and uniqueness of the auxiliary equilibrium, $(\ga,\gb)$ prescribed at history $h_\D$ is close to $\psi_{\gl_\D,V}$, so \eqref{eq:FSvalue} gives
\begin{align}\label{eq:HJBo1}
r u(\ga,\gb)
+\frac12\theta(\ga,\gb)^2
(V''(\gl_\D)-V'(\gl_\D))
=rV(\gl_\D)+o(1).
\end{align}
Sustaining an excess of $M_\D$ over $V$ requires a surplus of approximately $rM_\D$ per unit of time, whereas \eqref{eq:HJBo1} permits a surplus of only $o(1)$. Hence $rM_\D\le o(1)$, giving \eqref{eq:limMk}.

\section{Behavior}\label{sec:behavior}

We next show that, as periods shorten, equilibrium behavior converges to the FS prescription. Let $\Sigma_\D(\gl)$ denote the set of equilibria with period length $\D$ and prior belief $\gl$. For a given equilibrium, let $(\ga_n(h_n),\gb_n(h_n))$ and $\gl_n(h_n)$ denote the prescribed action profile and the belief at period-$n$ history $h_n$.

\begin{thm*}\label{thm:behavior}
Suppose that \cref{ass:FSconditions} holds, and let $V$ be the normal type's value function in \cref{thm:benchmark}. Let $\diff$ be a metric inducing the product weak topology on $\Delta(A)\times\Delta(B)$.\footnote{For example, take the sum of the Prokhorov metrics on $\Delta(A)$ and $\Delta(B)$.} Then
\begin{align}\label{eq:behaviorconvergence}
\lim_{\D\to0}\sup_{\gl_0\in\bR}\sup_{\gs\in\Sigma_\D(\gl_0)}
\bE_\gs\bigg[
(1-\gd)\sum_{n=0}^\infty\gd^n
\underbrace{\diff((\ga_n(h_n),\gb_n(h_n)),\psi_{\gl_n(h_n), V} )}_{(\ast)} \,
\bigg|\, \xi^0
\bigg]=0.
\end{align}
\end{thm*}

In \eqref{eq:behaviorconvergence}, $(\ast)$ measures how far the action profile at history $h_n$ departs from the FS prescription $\psi_{\gl_n(h_n),V}$ at the belief corresponding to that history. \Cref{thm:behavior} states that, conditional on the normal type, departures larger than any fixed size occupy a vanishing share of expected discounted time as periods shorten, even though equilibrium play may depend on the entire history. This is a natural discrete-time counterpart of FS's essential uniqueness, which identifies equilibrium play only up to sets of times of measure zero. As with \cref{thm:payoffs}, uniformity over prior beliefs and equilibria implies that \cref{thm:behavior} holds from every  history onward.

\Cref{thm:behavior} is not a corollary of \cref{thm:payoffs}: payoffs close to the FS value need not force actions close to the FS prescription. Because each period is short, a deviation changes the current payoff by only order $\D$. Continuation payoffs can therefore differ from the FS value $V$ by amounts that vanish as $\D\to0$, as \cref{thm:payoffs} allows, and still vary across signals enough to offset this gain, providing incentives beyond those from $V$. We rule this out with a variance argument: we show that, as periods shorten, the gap between the continuation payoff and the FS value at the current belief varies too little across signals to provide substantial incentives beyond those provided by the FS value, except at histories that occupy a vanishing share of expected discounted time, uniformly over prior beliefs and equilibria.

We give the proof of \cref{thm:behavior} in full below because its key step, the variance argument, is new: unlike payoff convergence, behavior convergence has no familiar argument to build on.

\begin{proof}[Proof of \cref{thm:behavior}]

Let
\begin{align*}
\overline\ve_\D:=\sup_{\gl\in\bR}\sup_{w\in\mathcal E_\D(\gl)}|w-V(\gl)|
\end{align*}
denote the largest gap between an equilibrium payoff and the FS value at the same belief, which vanishes as $\D\ra0$ by \cref{thm:payoffs}. Fix a prior belief $\gl_0\in\bR$ and an equilibrium $\gs\in\Sigma_\D(\gl_0)$. At history $h_n$, let $(\ga_n,\gb_n)$ be the prescribed action profile and $W_n$ the normal type's continuation payoff, and write $\ve_n:=W_n-V(\gl_n)$ for the payoff gap. Since every continuation is an equilibrium at its current belief,
\begin{align}\label{eq:boundD}
|\ve_n|\le\overline\ve_\D.
\end{align}
Let $\bE_n$ and $\bVar_n$ denote the expectation and the variance conditional on $h_n$ and on the normal type, and let $\bE_{n,\widetilde a}$ denote the expectation when the normal type deviates to $\widetilde a$ at this history. Below, $C$ denotes a generic positive constant: its value may change from line to line, but it does not depend on the period length, belief, history, or equilibrium.

We first show that the large player's action moves the square root of the signal density by only order $\sqrt\D$ in $L^2$. Let $p_\ga$ denote the density of the standardized signal $y_n := x_n/(s(\gb_n)\sqrt\D)$ in each period $n$ when the large player plays $\ga$, and let $\|\cdot\|_2$ denote the $L^2$ norm. Then, for all $\ga,\ga'\in\Delta(A)$,
\begin{align}\label{eq:hellingerbound}
\|\sqrt{p_{\ga'}}-\sqrt{p_\ga}\|_2
\le \frac 1 2 \sqrt{\iint\left[m(a',\gb_n)-m(a,\gb_n)\right]^2\ga'(\diff a')\,\ga(\diff a)\,\D} \le C\sqrt\D,
\end{align}
where the last inequality holds because $m$ is bounded. Indeed, under action $a$, the standardized signal has density $f(\cdot-c_a)$, where $c_a:=\mu(a,\gb_n)\sqrt\D/s(\gb_n)$, so $p_\ga=\int_A f(\cdot-c_a)\,\ga(\diff a)$. Because $f$ is positive and absolutely continuous, so is $\sqrt f$, and $\|(\sqrt f)'\|_2^2=I(f)/4<\infty$. Writing $\sqrt{f(\cdot-c)}-\sqrt{f(\cdot-c')}$ as an integral of $(\sqrt f)'$ and applying Minkowski's integral inequality \citep[Theorem~6.19]{folland1999real} gives, for all $c,c'\in\bR$,
\begin{align*}
\left\|\sqrt{f(\cdot-c)}-\sqrt{f(\cdot-c')} \right\|_2^2 \le \frac{I(f)(c-c')^2}{4}.
\end{align*}
Since $\sqrt{I(f)}\,c_a=m(a,\gb_n)\sqrt\D$ by the definition of $m$ in \eqref{eq:theta}, this proves \eqref{eq:hellingerbound} for pure actions. Because $(q,q')\mapsto(\sqrt q-\sqrt{q'})^2$ is jointly convex, Jensen's inequality and Tonelli's theorem extend it to mixed actions.

We next show that the payoff gap varies little across signals:
\begin{align}\label{eq:varbound}
\bE_0\!\left[(1-\gd)\sum_{n=0}^\infty\gd^n\frac{\bVar_n(\ve_{n+1})}{\D} \right]\le C\overline\ve_\D.
\end{align}
We first show that the drift of the payoff gap satisfies $|\bE_n[\ve_{n+1}]-\ve_n|\le C\D$. Using the definition of $\ve_n$ to rewrite the normal type's payoff recursion $W_n=(1-\gd)u(\ga_n,\gb_n)+\gd\bE_n[W_{n+1}]$ at history $h_n$, we have
\begin{align}\nonumber
&~ \ve_n-\gd\bE_n[\ve_{n+1}] \\
=&~ (1-\gd)\left[u(\ga_n,\gb_n)-V(\gl_n)\right]+\gd\left(\bE_n[V(\gl_{n+1})]-V(\gl_n)\right). \label{eq:recursion}
\end{align}
The first term of \eqref{eq:recursion} is $O(\D)$. It remains to show the same for the second term. Let $\eta_n:=\sqrt{p_{\widehat\ga}(y_n)/p_{\ga_n}(y_n)}-1$, so that Bayes' rule gives $\gl_{n+1}=\gl_n+2\log(1+\eta_n)$. The functions $V$, $V'$, and $V''$ are bounded: $V$ by \cref{thm:benchmark}, and $V'$ and $V''$ by Proposition C.2 of FS. Observe that $|V(\gl_{n+1})-V(\gl_n)-2V'(\gl_n)\eta_n| \le C\eta_n^2$. If $|\eta_n|\le1/2$, then $|2\log(1+\eta_n)-2\eta_n|\le C\eta_n^2$ and $|2\log(1+\eta_n)|\le C|\eta_n|$, so the bound follows from a second-order Taylor expansion of $V$ around $\gl_n$. If $|\eta_n|>1/2$, the left side is at most $2\sup|V|+2\sup|V'|\,|\eta_n|$, which is at most $C\eta_n^2$. Taking expectations conditional on $h_n$ therefore gives
\begin{align*}
\left|\bE_n[V(\gl_{n+1})]-V(\gl_n)\right|&\le 2|V'(\gl_n)|\,\left|\bE_n[\eta_n]\right|+C\bE_n[\eta_n^2] = O(\D),
\end{align*}
where the equality follows because $\bE_n[(1+\eta_n)^2]=1$ and so $\bE_n[\eta_n]=-\frac12\bE_n[\eta_n^2]$, and because $\bE_n[\eta_n^2]=\|\sqrt{p_{\widehat\ga}}-\sqrt{p_{\ga_n}}\|_2^2=O(\D)$ by \eqref{eq:hellingerbound}. Hence the right side of \eqref{eq:recursion} is $O(\D)$, and since $1-\gd=O(\D)$, $|\bE_n[\ve_{n+1}]-\ve_n|\le C\D$. Using $\bVar_n(\ve_{n+1})=\bE_n[\ve_{n+1}^2]-(\bE_n[\ve_{n+1}])^2$ and $\bE_0[\bE_n[\ve_{n+1}^2]]=\bE_0[\ve_{n+1}^2]$, we obtain
\begin{align}
&~\bE_0\!\left[(1-\gd)\sum_{n=0}^\infty\gd^n\frac{\bVar_n(\ve_{n+1})}{\D}\right]\nonumber\\
=&~ \frac{1-\gd}{\D}\sum_{n=0}^\infty\gd^n\left(\bE_0[\ve_{n+1}^2]-\bE_0[\ve_n^2]\right) -\frac{1-\gd}{\D}\sum_{n=0}^\infty\gd^n\,\bE_0\!\left[\left(\bE_n[\ve_{n+1}]-\ve_n\right)\left(\bE_n[\ve_{n+1}]+\ve_n\right)\right]\nonumber\\
\le&~ \frac{1-\gd}{\D}\left((1-\gd)\sum_{n=1}^\infty\gd^{n-1}\bE_0[\ve_n^2]-\ve_0^2\right)+C\overline\ve_\D\nonumber\\
\le&~ \frac{1-\gd}{\D}\,(\overline\ve_\D)^2+C\overline\ve_\D\nonumber\\
\le&~ C\overline\ve_\D, \nonumber
\end{align}
giving \eqref{eq:varbound}. The first inequality uses a telescoping argument (adjusted for discounting), together with $|\bE_n[\ve_{n+1}]-\ve_n|\le C\D$ and $|\bE_n[\ve_{n+1}]+\ve_n|\le2\overline\ve_\D$. The second uses \eqref{eq:boundD}, and the last uses that $(1-\gd)/\D$ and $\overline\ve_\D$ are bounded.

Our next step is to show that this variation provides little incentive:
\begin{align}\label{eq:maindeviationbound}
\bE_0\!\left[(1-\gd)\sum_{n=0}^\infty\gd^n\sup_{\widetilde a\in A}\frac{\left|\bE_{n,\widetilde a}[\ve_{n+1}]-\bE_n[\ve_{n+1}]\right|}{\D} \right]
\le C\sqrt{\overline\ve_\D}+C\overline\ve_\D.
\end{align} 
Let $g(y):=\bE_n[\ve_{n+1}\mid y_n=y]-\bE_n[\ve_{n+1}]$, so that $\int g^2p_{\ga_n}\,\diff y\le\bVar_n(\ve_{n+1})$ and $|g|\le2\overline\ve_\D$. Writing $p_{\widetilde a}-p_{\ga_n}=2\sqrt{p_{\ga_n}}\,(\sqrt{p_{\widetilde a}}-\sqrt{p_{\ga_n}})+(\sqrt{p_{\widetilde a}}-\sqrt{p_{\ga_n}})^2$ and applying the Cauchy--Schwarz inequality to the first term gives
\begin{align}
\frac{\left|\bE_{n,\widetilde a}[\ve_{n+1}]-\bE_n[\ve_{n+1}]\right|}{\D}
&=\left|\int\frac{g\,(p_{\widetilde a}-p_{\ga_n})}{\D}\diff y\right| \nonumber \\
&\le2\sqrt{\frac{\bVar_n(\ve_{n+1})}{\D}}\,\frac{\|\sqrt{p_{\widetilde a}}-\sqrt{p_{\ga_n}}\|_2}{\sqrt\D} +2\overline\ve_\D\frac{\|\sqrt{p_{\widetilde a}}-\sqrt{p_{\ga_n}}\|_2^2}{\D} \nonumber \\
&\le C\sqrt{\frac{\bVar_n(\ve_{n+1})}{\D}}+C\overline\ve_\D, \label{eq:upbound}
\end{align}
where the last inequality follows from \eqref{eq:hellingerbound}. Since the right side of \eqref{eq:upbound} does not depend on $\widetilde a$, taking expected discounted averages and applying Jensen's inequality and \eqref{eq:varbound} to its first term gives \eqref{eq:maindeviationbound}.

Since the payoff gap provides little incentive, the normal type's incentives come mainly from $V$. We next show that, on average over time, prescribed play therefore nearly satisfies his incentive condition (b) of \cref{def:aux} at weight $V'(\gl_n)/r$. We use an expansion derived in the proof of \cref{thm:payoffs}, which holds uniformly over histories, deviations, and equilibria:
\begin{align}\label{eq:deviationexpansion}
\begin{multlined}[t][12cm]
\bE_{n,\widetilde a}[V(\gl_{n+1})]-\bE_n[V(\gl_{n+1})]\\
=\theta(\ga_n,\gb_n)\left[m(\widetilde a,\gb_n)-m(\ga_n,\gb_n)\right]V'(\gl_n)\D+o(\D).
\end{multlined}
\end{align}
Heuristically, a signal moves the log-odds by approximately $\theta(\ga_n,\gb_n)\sqrt\D$ times the score of the noise normalized to unit variance, and a deviation to $\widetilde a$ shifts the mean of this normalized score from zero to approximately $[m(\widetilde a,\gb_n)-m(\ga_n,\gb_n)]\sqrt\D$. A first-order expansion of $V$ then gives \eqref{eq:deviationexpansion}. Define the normal type's incentive error in condition (b) of \cref{def:aux} by
\begin{align*}
\mathrm{error}_n:=\sup_{\widetilde a\in A}\left\{u(\widetilde a,\gb_n)-u(\ga_n,\gb_n)+\frac{V'(\gl_n)}{r}\theta(\ga_n,\gb_n)\left[m(\widetilde a,\gb_n)-m(\ga_n,\gb_n)\right]\right\},
\end{align*}
which is nonnegative because the expression in braces averages to zero under $\ga_n$. After substituting $W_{n+1}=\ve_{n+1}+V(\gl_{n+1})$ and dividing by $1-\gd$, his incentive constraint at history $h_n$ states that, for every $\widetilde a\in A$,
\begin{align*}
u(\widetilde a,\gb_n)-u(\ga_n,\gb_n)+\frac{\gd}{1-\gd}\left(\bE_{n,\widetilde a}[V(\gl_{n+1})]-\bE_n[V(\gl_{n+1})]\right)
\le\frac{\gd}{1-\gd}\left(\bE_n[\ve_{n+1}]-\bE_{n,\widetilde a}[\ve_{n+1}]\right).
\end{align*}
By \eqref{eq:deviationexpansion} and $(1-\gd)/\D\to r$, the left side equals the expression in braces in the definition of $\mathrm{error}_n$ plus $o(1)$, uniformly. Since $\gd\D/(1-\gd)$ is bounded, taking the supremum over $\widetilde a$ gives
\begin{align*}
\mathrm{error}_n\le C\sup_{\widetilde a\in A}\frac{\left|\bE_{n,\widetilde a}[\ve_{n+1}]-\bE_n[\ve_{n+1}]\right|}{\D}+o(1)
\end{align*}
uniformly, so the expected discounted average of $\mathrm{error}_n$ vanishes by \eqref{eq:maindeviationbound}.

It remains to turn small incentive errors into small distances from the FS prescription. Fix $\rho>0$. Let $K_\rho$ be the set of $(\ga,\gb,\gl)\in\Delta(A)\times\Delta(B)\times\overline\bR$ that satisfy condition (a) of \cref{def:aux} and have $\diff((\ga,\gb),\psi_{\gl,V})\ge\rho$. This set is compact because condition (a) is closed and the FS prescription is continuous on $\overline\bR$. The incentive error is continuous on $K_\rho$. It is also positive there: a zero error would make $(\ga,\gb)$ an auxiliary equilibrium at belief $\gl$ and weight $V'(\gl)/r$, hence equal to $\psi_{\gl,V}$ by \cref{ass:FSconditions}, which is impossible on $K_\rho$; its minimum $\rho'$ on $K_\rho$ is therefore positive. Since equilibrium profiles satisfy condition (a), $\diff((\ga_n,\gb_n),\psi_{\gl_n,V})\le\rho+(\mathrm{diam}/\rho')\,\mathrm{error}_n$, where $\mathrm{diam}$ is the diameter of $\Delta(A)\times\Delta(B)$ under $\diff$. Hence
\begin{align*}
&~ \limsup_{\D\to0}\sup_{\gl_0\in\bR}\sup_{\gs\in\Sigma_\D(\gl_0)}\bE_0\!\left[(1-\gd)\sum_{n=0}^\infty\gd^n\,\diff((\ga_n,\gb_n),\psi_{\gl_n,V})\right] \\
\le&~ \rho+\frac{\mathrm{diam}}{\rho'}\limsup_{\D\to0}\sup_{\gl_0\in\bR}\sup_{\gs\in\Sigma_\D(\gl_0)}\bE_0\!\left[(1-\gd)\sum_{n=0}^\infty\gd^n\,\mathrm{error}_n\right] \\
=&~ \rho,
\end{align*}
where the equality holds because the expected discounted average of $\mathrm{error}_n$ vanishes uniformly over prior beliefs and equilibria. Letting $\rho\searrow0$ proves \eqref{eq:behaviorconvergence}.
\end{proof}

\section{Beliefs}\label{sec:beliefs}

We next show that, as periods shorten, conditional on the normal type, the belief path converges in distribution to the solution of the FS belief equation \eqref{eq:FSbelief}, whichever equilibrium is played for each period length.

\begin{thm*}\label{thm:beliefs}
Suppose that \cref{ass:FSconditions} holds, and let $V$ be the normal type's value function in \cref{thm:benchmark}. Along any sequence of period lengths $\D\to0$, take an equilibrium $\gs^\D\in\Sigma_\D(\gl_0)$ for each $\D$, and let $\gl^\D_n$ denote the belief in period $n$ under $\gs^\D$. As $\D \ra 0$, conditional on the normal type, the belief process $(\gl^\D_{\lfloor t/\D\rfloor})_{t\ge0}$ converges in distribution in $D(\bR_+,\bR)$ to the unique solution of \eqref{eq:FSbelief} with initial value $\gl_0$.
\end{thm*}

\Cref{thm:beliefs} is not a direct corollary of \cref{thm:behavior}. If play followed the FS prescription at every history, the FS belief dynamics would follow directly. \Cref{thm:behavior}, however, shows only that play is close to the FS prescription on average over time.

The key observation underlying \cref{thm:beliefs} is that the belief accumulates many small changes over time, so departures from the FS prescription on a vanishing share of time have a vanishing effect on its path. Because a single change can be large with small probability, we work with the conditional mean and variance of the truncated change $\chi(\gl_{n+1}-\gl_n)$, where $\chi:\bR\to\bR$ is continuous, has compact support, and equals the identity function on $[-1,1]$. By \cref{thm:behavior}, the sums of these conditional means and variances approach the accumulated drift and squared volatility of the FS belief equation \eqref{eq:FSbelief}. As in \cref{sec:behavior}, write $\bE_n$ and $\bVar_n$ for the expectation and the variance conditional on the history $h_n$ and on the normal type, and suppress the superscript $\D$ on beliefs. As we show in the proof, for any fixed horizon $T$,
\begin{align*}
\sup_{t\le T}\,\left|\sum_{n<\lfloor t/\D\rfloor}\bE_n[\chi(\gl_{n+1}-\gl_n)]+\frac12\int_0^t\theta(\psi_{\gl_{\lfloor s/\D\rfloor},V})^2\diff s\right|&\to0,\\[0.25em]
\sup_{t\le T}\,\left|\sum_{n<\lfloor t/\D\rfloor}\bVar_n(\chi(\gl_{n+1}-\gl_n))-\int_0^t\theta(\psi_{\gl_{\lfloor s/\D\rfloor},V})^2\diff s\right|&\to0
\end{align*}
in probability, with respect to the equilibrium distribution over histories conditional on the normal type. In addition, because the informativeness of a single signal vanishes as periods shorten, the truncation does not affect the limit: for every $\ve>0$,
\begin{align*}
\sum_{n<\lfloor T/\D\rfloor}\bP_n (|\gl_{n+1}-\gl_n|>\ve )\to0
\end{align*}
in probability, where $\bP_n$ denotes probability conditional on the history $h_n$ and on the normal type. These properties are the hypotheses of the diffusion-approximation theorem of \citet{ispany2010note}, which implies that the belief process $(\gl^\D_{\lfloor t/\D\rfloor})_{t\ge0}$ converges in distribution in $D(\bR_+,\bR)$ to the unique solution of \eqref{eq:FSbelief}.

\section{Commitment type}
\label{sec:commitment}

We next study outcomes conditional on the commitment type. Because this type is nonstrategic, the argument behind \cref{thm:payoffs} does not apply, so we first establish convergence of behavior and beliefs and then derive his payoffs from them.

\subsection{Behavior and beliefs}

\begin{thm*}\label{thm:commitment}
Suppose that \cref{ass:FSconditions} holds, and let $V$ be the normal type's value function in \cref{thm:benchmark}. Let $\diff$ be a metric inducing the product weak topology on $\Delta(A)\times\Delta(B)$.
\begin{enumerate}[label=\textnormal{(\alph*)}]
\item Behavior converges to the FS prescription conditional on the commitment type:
\begin{align*}
\lim_{\D\to0}\sup_{\gl_0\in\bR}\sup_{\gs\in\Sigma_\D(\gl_0)}
\bE_\gs\bigg[(1-\gd)\sum_{n=0}^\infty\gd^n\,\diff((\ga_n(h_n),\gb_n(h_n)),\psi_{\gl_n(h_n),V})\,\bigg|\,\widehat\xi\bigg]=0.
\end{align*}
\item Along any sequence of period lengths $\D\to0$, take an equilibrium $\gs^\D\in\Sigma_\D(\gl_0)$ for each $\D$, and let $\gl^\D_n$ denote the belief in period $n$ under $\gs^\D$. As $\D\ra0$, conditional on the commitment type, the belief process $(\gl^\D_{\lfloor t/\D\rfloor})_{t\ge0}$ converges in distribution in $D(\bR_+,\bR)$ to the unique solution of \eqref{eq:FSbelief1} with initial value $\gl_0$.
\end{enumerate}
\end{thm*}

Parts (a) and (b) are the commitment-type counterparts of \cref{thm:behavior} and \cref{thm:beliefs}. We derive them from the two theorems by a change of measure. Fix $T>0$ and let $N:=\lfloor T/\D\rfloor$. By Bayes' rule, the likelihood ratio of the history $h_N$ under the commitment type relative to the normal type is $\expo^{\gl^\D_N-\gl_0}$. Under the normal type, \cref{thm:beliefs} implies that this ratio converges in distribution to $\expo^{\gl_T-\gl_0}=\exp(\int_0^T\theta_t\diff Z_t-\int_0^T\theta_t^2\diff t/2)$, where $(\gl_t)_{t\ge0}$ solves \eqref{eq:FSbelief} with initial value $\gl_0$ and $\theta_t:=\theta(\psi_{\gl_t,V})$. This limit has mean one because $\theta_t$ is bounded. By Le Cam's first lemma \citep[Lemma~6.4]{vandervaart1998asymptotic}, the distribution of $h_N$ under the commitment type is therefore contiguous with respect to that under the normal type: events whose probabilities vanish under the normal type as $\D\to0$ also have vanishing probabilities under the commitment type.

For part (a), the discounted distance between play and the FS prescription through period $N$ is bounded and, by \cref{thm:behavior}, vanishes in expectation, hence in probability, under the normal type. By contiguity, it also vanishes in probability, hence in expectation, under the commitment type. The remaining periods carry total discount weight $\gd^N$, which tends to $\expo^{-rT}$ as $\D\to0$ and is small when $T$ is large. This argument fixes the prior belief; for uniformity over prior beliefs, the proof extends \cref{thm:beliefs} to priors that vary with the period length and may diverge, by tracking changes in beliefs rather than their levels.

For part (b), a path-space version of Le Cam's third lemma \citep[Theorem~6.6]{vandervaart1998asymptotic}, proved in \cref{app:proofs}, implies that, under the commitment type, the belief process on $[0,T]$ converges in distribution to $(\gl_t)_{t\le T}$ under the probability measure with density $\expo^{\gl_T-\gl_0}$. By Girsanov's theorem, $\widehat Z_t:=Z_t-\int_0^t\theta_s\diff s$ is a Brownian motion under this measure, so
\begin{align*}
\diff\gl_t=-\frac12\theta_t^2\diff t+\theta_t\diff Z_t=\frac12\theta_t^2\diff t+\theta_t\diff \widehat Z_t,
\end{align*}
which is \eqref{eq:FSbelief1}. Since $T$ is arbitrary, this gives part (b).

\subsection{Payoff}

We next turn to the commitment type's payoff. Although the commitment type does not optimize, we evaluate his play with the large player's stage payoff and the discount rate $r$. At history $h_n$, define his continuation payoff by
\begin{align*}
\widehat W_\D(\gs,h_n)
:=(1-\gd)\bE_\gs\!\left[\sum_{k=0}^\infty\gd^k u(\widehat\ga,\gb_{n+k})\,\middle|\,\widehat\xi,h_n\right]\!.
\end{align*}
The corresponding FS continuation payoff at belief $\gl$ is
\begin{align*}
\widehat V(\gl):=\bE_{\gl}\!\left[\int_0^\infty r\expo^{-rt}u(\widehat\ga,\gb^V_{\gl_t})\diff t\right]\!,
\end{align*}
where $\gb^V_\gl$ denotes the small players' aggregate action in $\psi_{\gl,V}$, the expectation is taken under the commitment type, and $(\gl_t)_{t\ge0}$ follows \eqref{eq:FSbelief1} starting from $\gl$.

\begin{thm*}\label{thm:commitmentpayoffs}
Suppose that \cref{ass:FSconditions} holds. Then
\begin{align*}
\lim_{\D\to0}\sup_{\gl_0\in\bR}\sup_{\gs\in\Sigma_\D(\gl_0)}\sup_{n,h_n}
\bigl|\widehat W_\D(\gs,h_n)-\widehat V(\gl_n)\bigr|=0,
\end{align*}
where $\gl_n$ is the belief at history $h_n$.
\end{thm*}

\Cref{thm:commitmentpayoffs} follows from \cref{thm:commitment}. By part (a) and the uniform continuity of $u$, his stage payoff $u(\widehat\ga,\gb_n)$ is close to $u(\widehat\ga,\gb^V_{\gl_n})$ except during a vanishing share of expected discounted time. By part (b), the expected discounted average of $u(\widehat\ga,\gb^V_{\gl_n})$ converges to $\widehat V(\gl_0)$, because the discounted average is a bounded functional of the belief path that is continuous at continuous paths. Uniformity over histories requires priors that vary with the period length and may diverge, which the proof in \cref{app:proofs} handles.

\section{Small players}
\label{sec:small}

We next consider the small players' continuation payoffs conditional on each type of the large player. For a type $\xi\in\{\xi^0,\widehat\xi\}$, let $v_\xi$ denote a small player's stage payoff when the large player is of type $\xi$ and the normal type's prescribed action is $\ga$: $v_{\xi^0}(\ga,b,\gb):=v(\ga,b,\gb)$ and $v_{\widehat\xi}(\ga,b,\gb):=v(\widehat\ga,b,\gb)$. At history $h_n$, define small player $i$'s continuation payoff conditional on $\xi$, using the same discount rate $r$, by
\begin{align*}
W_\D^i(\gs,h_n;\xi)
:=(1-\gd)\bE_\gs\!\left[\sum_{k=0}^\infty\gd^k v_\xi(\ga_{n+k},b_{n+k}^i,\gb_{n+k})\,\middle|\,\xi,h_n\right]\!.
\end{align*}
Write $\bar v_\xi(\ga,\gb):=\int_B v_\xi(\ga,b,\gb)\gb(\diff b)$ for the small players' average stage payoff conditional on $\xi$. By \cref{ass:FSconditions}, almost every small player takes the same action at the FS prescription $\psi_{\gl,V}$. The corresponding continuation payoff of each small player at belief $\gl$ is
\begin{align*}
V^S(\gl;\xi):=\bE_{\gl}\!\left[\int_0^\infty r\expo^{-rt}v^V_\xi(\gl_t)\diff t\right]\!,
\end{align*}
where $v^V_\xi(\gl):=\bar v_\xi(\psi_{\gl,V})$ is the FS stage payoff at belief $\gl$, the expectation is taken under $\xi$, and $(\gl_t)_{t\ge0}$ follows \eqref{eq:FSbelief} if $\xi=\xi^0$ and \eqref{eq:FSbelief1} if $\xi=\widehat\xi$, starting from $\gl$.

\begin{thm*}\label{thm:small-player-payoffs}
Suppose that \cref{ass:FSconditions} holds. Then, for each type $\xi\in\{\xi^0,\widehat\xi\}$,
\begin{align*}
\lim_{\D\to0}\sup_{\gl_0\in\bR}\sup_{\gs\in\Sigma_\D(\gl_0)}\sup_{n,h_n}
\int_0^1\bigl|W_\D^i(\gs,h_n;\xi)-V^S(\gl_n;\xi)\bigr|\diff i=0,
\end{align*}
where $\gl_n$ is the belief at history $h_n$. Thus, for every $\ve>0$, the share of small players whose conditional continuation payoff differs from the FS payoff by more than $\ve$ converges to zero, uniformly over prior beliefs, equilibria, and histories.
\end{thm*}

\Cref{thm:small-player-payoffs} concerns individual small players, not only their average. Since $\gb_n$ is the distribution of actions across small players, the average over small players of $|v_\xi(\ga_n,b^i_n,\gb_n)-v^V_\xi(\gl_n)|$ is
\begin{align*}
\int_B\bigl|v_\xi(\ga_n,b,\gb_n)-v^V_\xi(\gl_n)\bigr|\gb_n(\diff b).
\end{align*}
This integral is continuous in the profile and the belief, and it vanishes at the FS prescription because almost every small player then takes the same action.\footnote{Without a common action, it need not vanish: small players who split between two best responses earn the same expected payoff given the public belief, but one action can do better against the normal type and the other against the commitment type.} By \cref{thm:behavior} for $\xi=\xi^0$ and \cref{thm:commitment}(a) for $\xi=\widehat\xi$, it is therefore small except during a vanishing share of expected discounted time, so the average over small players of $|W_\D^i(\gs,h_0;\xi)-\bE_\gs[(1-\gd)\sum_{n=0}^\infty\gd^n v^V_\xi(\gl_n)\mid\xi]|$ vanishes as $\D\to0$. As for \cref{thm:commitmentpayoffs}, convergence of the belief process, by \cref{thm:beliefs} for $\xi=\xi^0$ and \cref{thm:commitment}(b) for $\xi=\widehat\xi$, implies that the expected discounted average of $v^V_\xi(\gl_n)$ converges to $V^S(\gl_0;\xi)$, uniformly over prior beliefs and histories. Hence the integral in the theorem vanishes, and so does the share of small players whose payoff differs from the FS payoff by more than $\ve$, which by Markov's inequality is at most $1/\ve$ times the integral.

\section{FS as a frequent-interaction approximation}
\label{sec:implications}

Our results show that, when interaction is frequent, the FS model approximates the outcomes of every equilibrium. We now explain why calibrating the approximation needs care and how an analyst can check whether interaction is frequent enough for it to reach a given accuracy.

\paragraph{Calibration needs care.} To use the FS model as an approximation, an analyst must choose its volatility. A natural choice is the volatility of the Brownian limit of the signals: if the noise has finite variance $\sigma_z^2$, the sum of signals at a fixed profile has, after centering, a Brownian limit with volatility $s(\gb)\sigma_z$. The volatility that governs the frequent limit, however, is $s(\gb)/\sqrt{I(f)}$, which depends on the noise through its Fisher information rather than its variance. By the Cram\'er--Rao inequality, $\sigma_z^2 I(f)\ge1$, with equality only for normal noise, so calibrating to the Brownian limit overstates the noise in the signals unless the noise is normal.

The resulting differences in behavior can be large. Consider a product-choice game based on the example in \citet[Section~2]{faingold2011reputation}, with $r=1$ and either standard normal noise or Laplace noise with the same variance,
\begin{align}\label{eq:noisecomparison}
f_N(z)=\frac{1}{\sqrt{2\pi}}\expo^{-z^2/2}, \qquad
f_L(z)=\frac{1}{\sqrt{2}}\expo^{-\sqrt{2}|z|}.
\end{align}
The two noises give the same Brownian limit, but $I(f_N)=1$ and $I(f_L)=2$. By Corollary~1 of FS and a change of clock, Laplace noise therefore acts like halving the discount rate and doubling the speed of beliefs. Investment lies in $[0,1]$ and equals the drift of service quality, and the signal scale is one. The firm earns average demand minus half its squared investment, each small player's demand equals expected investment, and the commitment type invests $1/2$. From an initial commitment probability of $1/2$, the FS forecast of the normal type's expected investment over the next unit of time is $0.0481$ under normal noise and $0.0805$ under Laplace noise (\cref{tab:frequency-product}), about two-thirds higher. An analyst who calibrated the FS model to the common Brownian limit would miss this difference. When periods are short, expected investment in every equilibrium is close to the FS forecast.\footnote{Formally, fix a belief $\gl_0\in\bR$, a horizon $T>0$, and a continuous function $\kappa$ on $\Delta(A)\times\Delta(B)$, such as the normal type's mean action, and let $(\gl_t)_{t\ge0}$ solve \eqref{eq:FSbelief} from $\gl_0$. Then $\bE_\gs[\sum_{n<\lfloor T/\D\rfloor}\kappa(\ga_n,\gb_n)\D\mid\xi^0]$ converges to $\bE[\int_0^T\kappa(\psi_{\gl_t,V})\,\diff t]$ as $\D\to0$, uniformly over $\gs\in\Sigma_\D(\gl_0)$. Because discount weights are bounded below on $[0,T]$, \cref{thm:behavior} implies that replacing each prescribed profile by $\psi_{\gl_n,V}$ changes the expected total by a vanishing amount, and because the FS prescription is continuous, \cref{thm:beliefs}, applied along every sequence of equilibria, gives convergence after this replacement.} This relies on both \cref{thm:behavior} and \cref{thm:beliefs}: the forecast depends on how much the normal type invests at each reputation and on which reputations he reaches, and payoff convergence alone supplies neither.

\paragraph{How frequent is sufficiently frequent?} The answer depends on the application. At any period length, an analyst can compute bounds, uniform over equilibria, on how far equilibrium payoffs and predictions of play can lie from their FS counterparts; the period length is short enough for a target accuracy if these bounds fall below it.\footnote{A rate of convergence would not settle this issue, because it describes how fast the error vanishes, not how large the error is at a given period length.}

\Cref{app:computation} describes two recursive algorithms for these bounds. The first iterates on intervals of continuation payoffs at each belief, extending the recursion of \citet{abreu1990toward} as in the proof of \cref{thm:existence}; since every iterate contains the equilibrium payoff set, stopping at any iterate gives a valid bound on the payoff error. The second bounds predictions of play by adding the normal type's continuation payoff as a state variable, as in the promised-utility approach (\citealp{spear1987repeated}; \citealp{thomas1990income}).

\Cref{tab:frequency-product} reports these bounds for the product-choice game above; its last row gives the FS forecast up to numerical error. At eight interactions per unit of time, the payoff error is at most $0.0080$ under either noise, so eight interactions suffice for a payoff accuracy of $0.01$. At that frequency, the error in the investment forecast is at most $0.0150$ under normal noise and $0.0173$ under Laplace noise. At every frequency in the table, the lower bound on expected investment under Laplace noise exceeds the upper bound under normal noise, so investment is higher under Laplace noise in every equilibrium, not only in the limit.

\begin{table}[t]
\centering
\renewcommand{\arraystretch}{1.5}
\begin{tabular}{c cc cc}
\hline
& \multicolumn{2}{c}{Payoff error bound} & \multicolumn{2}{c}{Expected investment over one unit of time} \\
$1/\D$ & Normal & Laplace & Normal & Laplace \\
\hline
$2$ & $0.0107$ & $0.0175$ & $[0.0311,0.0449]$ & $[0.0518,0.0622]$ \\
$4$ & $0.0103$ & $0.0124$ & $[0.0306,0.0562]$ & $[0.0579,0.0738]$ \\
$8$ & $0.0069$ & $0.0080$ & $[0.0332,0.0581]$ & $[0.0633,0.0793]$ \\
\hline
FS & & & $[0.0481,0.0482]$ & $[0.0805,0.0806]$ \\
\hline
\end{tabular}
\caption{Payoff errors and investment forecasts in the product-choice game}\label{tab:frequency-product}
\end{table}

\section{Concluding remarks}\label{sec:conclusion}

Our results provide a frequent-interaction foundation for the FS model: under its regularity conditions, and with its volatility adjusted for the noise's Fisher information, it describes the limit of every discrete-time equilibrium as periods shorten. These conditions yield an essentially unique FS equilibrium, the case most appealing for applications and the one in which all discrete-time equilibria have a single candidate limit.

Two questions remain open. One is the case in which the FS model admits multiple equilibria: it is unknown which of them have discrete-time foundations and whether the answer depends on the noise only through its Fisher information. The other is information that arrives in jumps, as under Poisson monitoring: punishments after bad news can then remain effective as periods shorten (\citealp{abreu1991information}; \citealp{fudenberg2007continuous}; \citealp{sannikov2010role}), so the argument behind \cref{thm:payoffs} does not apply.

\pagebreak

\appendix

\section{Proofs}\label{app:proofs}

\subsection{Proof of \cref{thm:existence}}

Fix $\D>0$ and let $\bar u:=\sup_{a,\gb}|u(a,\gb)|$. All payoffs below are the normal type's. Following \citet{abreu1990toward}, we start with $[-\bar u,\bar u]$ at each belief and retain the payoffs that can be supported by one period of play and promises in the preceding intervals. We show that each payoff in the limit can be delivered in equilibrium.

\paragraph{Step 1. Describe one period of play.} Let $\mathcal W$ assign a nonempty compact interval in $[-\bar u,\bar u]$ to each belief $\gl\in\bR$, and suppose that $\mathcal W$ has a closed graph. Fix the profile $(\ga,\gb)$ prescribed after the current realization of public randomization. For the standardized signal $y=x/(s(\gb)\sqrt\D)$, the density under a mixed action $\ga'$ and the updated log-odds under prescribed play are
\begin{align*}
p_{\ga',\gb}(y)
&:=\int_A f\!\left(y-\frac{\mu(a,\gb)\sqrt\D}{s(\gb)}\right)\ga'(\diff a),&
\gl'(y)&:=\gl+\log\frac{p_{\widehat\ga,\gb}(y)}{p_{\ga,\gb}(y)}.
\end{align*}
Let $\gamma(y)$ be the continuation payoff promised after signal $y$. Given this promise, the normal type's payoff from choosing $\ga'$ is
\begin{align*}
J^A(\ga',\gb,\gamma):=(1-\gd)u(\ga',\gb)+\gd\int_{\bR}\gamma(y)p_{\ga',\gb}(y)\diff y.
\end{align*}
A deviation changes the density in this integral. The promise and the updating rule are held fixed. For the small players, write the expected stage payoff from a mixed action $\gb'$ as
\begin{align*}
J^B_{\gl}(\ga,\gb,\gb'):=\int_B\bigl[\phi(\gl)v(\widehat\ga,b,\gb)+(1-\phi(\gl))v(\ga,b,\gb)\bigr]\gb'(\diff b).
\end{align*}
Maximizing this expression over $\gb'$ selects precisely the distributions supported on pure best responses.

Let $\Omega:=\{\gamma\in L^\infty(\bR):\|\gamma\|_\infty\le\bar u\}$, endowed with the weak-$*$ topology. Since every signal law has a density, changing $\gamma$ on a Lebesgue-null set preserves all one-period payoffs. Given $(\ga,\gb,\gamma)$, let $\Gamma_{\mathcal W,\gl}(\ga,\gb,\gamma)$ consist of the triples $(\widetilde\ga,\widetilde\gb,\widetilde\gamma)\in\Delta(A)\times\Delta(B)\times\Omega$ satisfying
\begin{align*}
\widetilde\ga&\in\argmax_{\ga'\in\Delta(A)}J^A(\ga',\gb,\gamma),\\
\widetilde\gb&\in\argmax_{\gb'\in\Delta(B)}J^B_{\gl}(\ga,\gb,\gb'),\\
\widetilde\gamma(y)&\in\mathcal W(\gl'(y))\qquad\text{for almost every }y.
\end{align*}
Write $\mathrm{FP}_{\mathcal W}(\gl)$ for the fixed points of this correspondence. At a fixed point, both best-response conditions hold and the promise is feasible at the updated belief.

\begin{lem*}\label{lem:fixedpoint}
The correspondence $\mathrm{FP}_{\mathcal W}$ has nonempty compact values and a closed graph.
\end{lem*}

\begin{proof}[Proof of \cref{lem:fixedpoint}]
The mixed action spaces are compact and metrizable in the weak topology. By the Banach--Alaoglu theorem and separability of $L^1(\bR)$, $\Omega$ is also compact and metrizable in its weak-$*$ topology. If $(\ga'_j,\gb_j)\to(\ga',\gb)$, continuity of $f,\mu,s$ and compactness of $A$ give $p_{\ga'_j,\gb_j}(y)\to p_{\ga',\gb}(y)$ for every $y$. Since these are probability densities, convergence also holds in $L^1$ by Scheff\'e's lemma. Thus $J^A$ is jointly continuous. Indeed, replacing the density by its limit changes the integral by at most $\bar u\|p_{\ga'_j,\gb_j}-p_{\ga',\gb}\|_1$, and weak-$*$ convergence of the promises gives convergence against the limiting density. Continuity of $v$ likewise gives joint continuity of $J^B_{\gl}$. Both objectives are affine in the player's own mixed action. Their best-response correspondences therefore have nonempty compact convex values and closed graphs.

Write $\mathcal W(\gl)=[\underline W(\gl),\overline W(\gl)]$. Since $\mathcal W$ has a closed graph and all its values lie in $[-\bar u,\bar u]$, $\underline W$ is lower semicontinuous and $\overline W$ is upper semicontinuous. In particular, $y\mapsto\underline W(\gl'(y))$ is a feasible promise, and the set of feasible promises is convex. To check its closed graph, suppose $(\gl_j,\ga_j,\gb_j)\to(\gl,\ga,\gb)$ and feasible promises $\gamma_j$ converge weak-$*$ to $\gamma$. Positivity and pointwise convergence of the signal densities give $\gl'_j(y)\to\gl'(y)$ for every $y$. For each nonnegative $g\in L^1(\bR)$, upper semicontinuity and Fatou's lemma applied to $g(\bar u-\overline W(\gl'_j))$ give
\begin{align*}
\int g(y)\gamma(y)\diff y
&=\lim_j\int g(y)\gamma_j(y)\diff y\\
&\le\limsup_j\int g(y)\overline W(\gl'_j(y))\diff y
\le\int g(y)\overline W(\gl'(y))\diff y.
\end{align*}
The analogous lower bound holds with $\underline W$. Since the bounds hold for every such $g$, $\gamma(y)\in\mathcal W(\gl'(y))$ almost everywhere.

Thus $\Gamma_{\mathcal W,\gl}$ has nonempty compact convex values and a graph that is closed jointly in $\gl$ and the triple. For each $\gl$, the Kakutani--Fan--Glicksberg theorem gives a fixed point on the compact convex set $\Delta(A)\times\Delta(B)\times\Omega$. Joint closedness then gives the closed graph of $\mathrm{FP}_{\mathcal W}$ and compactness of its values.
\end{proof}

\paragraph{Step 2. Iterate the payoff bounds.} Given $\mathcal W$, the current realization of public randomization can select between two fixed points at the same belief. The resulting interval of candidate payoffs before the draw is
\begin{align*}
(\mathbf B\mathcal W)(\gl):=\operatorname{co}\bigl\{J^A(\ga,\gb,\gamma):(\ga,\gb,\gamma)\in\mathrm{FP}_{\mathcal W}(\gl)\bigr\}.
\end{align*}
By \cref{lem:fixedpoint} and continuity of $J^A$, the two endpoints are attained. The graph of $\mathbf B\mathcal W$ is closed as well. Along any convergent sequence of beliefs and payoffs in its graph, pass to a subsequence on which the two supporting triples and their lottery weight converge. The limiting triples are feasible at the limiting belief and their lottery delivers the limiting payoff.

Start from $\mathcal W^0(\gl)=[-\bar u,\bar u]$ and set $\mathcal W^{k+1}=\mathbf B\mathcal W^k$. The first iterate lies in $\mathcal W^0$ because the flow payoff and the promise are bounded by $\bar u$ in absolute value. A smaller set of promises can only reduce the set of fixed points, so $\mathbf B$ preserves inclusion. The iterates therefore decrease, and $\mathcal W^\infty(\gl):=\bigcap_{k\ge0}\mathcal W^k(\gl)$ is a nonempty compact interval at every belief. Its graph is closed.

\begin{lem*}\label{lem:selfgeneration}
$\mathcal W^\infty=\mathbf B\mathcal W^\infty$.
\end{lem*}

\begin{proof}[Proof of \cref{lem:selfgeneration}]
Monotonicity gives $\mathbf B\mathcal W^\infty\subseteq\mathcal W^{k+1}$ for every $k$, and hence $\mathbf B\mathcal W^\infty\subseteq\mathcal W^\infty$. For the reverse inclusion, fix $W\in\mathcal W^\infty(\gl)$. For every $k$, a lottery over two triples in $\mathrm{FP}_{\mathcal W^k}(\gl)$ delivers $W$. The triples all lie in the compact set $\mathrm{FP}_{\mathcal W^0}(\gl)$. Pass to a subsequence along which both triples and the lottery weight converge. For every fixed $j$, the triples belong to the closed set $\mathrm{FP}_{\mathcal W^j}(\gl)$ once $k\ge j$, so their limits belong to it as well. The limiting promises thus lie in $\mathcal W^j(\gl'(y))$ for almost every $y$ and every $j$, with the posterior computed for the corresponding limiting triple. Taking the countable intersection gives feasibility in $\mathcal W^\infty$ almost everywhere. By continuity of $J^A$, the limiting lottery still delivers $W$.
\end{proof}

\paragraph{Step 3. Construct an equilibrium.} For each $W\in\mathcal W^\infty(\gl)$, choose a lottery weight and two triples that deliver $W$ as in \cref{lem:selfgeneration}. The fixed-point conditions and the payoff identity define a closed graph with nonempty compact sections. The weights and pairs of triples range over a compact metric space. Thus the set of parameters $(\gl,W)$ admitting a choice in any closed subset of that space is closed. Every open subset is a countable union of closed sets, so the correspondence is weakly measurable. The measurable selection theorem then gives a Borel choice as a function of $(\gl,W)$.

To specify continuation play after every signal, we need a value of each selected promise $\gamma$ at every $y$. For the selected triple, take
\begin{align*}
\operatorname{proj}_{\mathcal W^\infty(\gl'(y))}
\left(\limsup_{m\to\infty}m\int_y^{y+1/m}\gamma(z)\diff z\right).
\end{align*}
The average is jointly continuous in $(\gamma,y)$ for each $m$, since interval indicators vary continuously in $L^1$ with $y$. The endpoints of the projection interval are Borel functions of the updated belief, so this formula gives a jointly Borel promise. By the Lebesgue differentiation theorem and feasibility, it agrees with $\gamma$ almost everywhere. It therefore preserves the expected promise under prescribed play and under every deviation.

Use the current realization of public randomization to select the triple, prescribe its action profile, and after signal $y$ continue from the updated belief and the promised payoff just constructed. To implement $\gb$, use the small player's index $i\in[0,1]$ to sample $\gb$ by a Borel map of $(\gb,i)$, as is possible for any compact metric action space. If an assigned action lies outside $\supp(\gb)$, replace it by a measurably selected action in $\supp(\gb)$. This changes a null set of indices at each history and gives every small player a pure best response.

Under prescribed play, the one-period payoff identity holds before each draw. Iterating it for $N$ periods leaves a discounted terminal promise bounded in absolute value by $\gd^N\bar u$, which tends to zero. Thus $W$ is the normal type's actual continuation payoff. After each realized draw, the normal type's one-period incentive inequality holds for every action. Iterating these inequalities under any continuation deviation bounds its expected payoff by the prescribed payoff, since the discounted terminal promise again vanishes. The small players best respond and beliefs follow Bayes' rule after every signal. After an unexpected aggregate, use the actual aggregate in Bayes' rule and continue from the lower endpoint at the updated belief, as in \cref{sec:model}. This gives a public sequential equilibrium at every initial belief. Conversely, every equilibrium payoff before the draw lies in $\mathcal W^0$. If every equilibrium continuation payoff lies in $\mathcal W^k$, one-period decomposition puts the current payoff in $\mathbf B\mathcal W^k$. Thus every such payoff belongs to $\mathcal W^\infty$.

Finally, suppose $A$ is finite. At every belief, each endpoint of $\mathcal W^\infty$ is attained by a single triple. We show that the promise in each such triple can itself be chosen to assign an endpoint after every signal. This will let us start from one endpoint and continue from another without using a realization of public randomization.

Fix a supporting triple $(\ga,\gb,\gamma)$. Among the feasible promises, consider those $\widetilde\gamma$ satisfying $\int\widetilde\gamma(y)p_{a,\gb}(y)\diff y=\int\gamma(y)p_{a,\gb}(y)\diff y$ for every $a\in A$, where $p_{a,\gb}$ denotes the density under pure action $a$. These equalities preserve both the prescribed payoff and every deviation payoff. The set is nonempty, convex and weak-$*$ compact by Step~1. Any extreme point of this set takes endpoint values almost everywhere. Otherwise, on a set of positive finite Lebesgue measure the promise would be at least some $\varepsilon>0$ from both endpoints. Split this set into $|A|+1$ subsets of positive measure. Their vectors of probabilities under the $|A|$ pure actions are linearly dependent. A nonzero linear combination of the subset indicators therefore integrates to zero under every action. Scaling it to have absolute value at most $\varepsilon$ and adding or subtracting it gives two distinct feasible promises with the same expectations, contradicting extremality.

To select an extreme point measurably, maximize $\sum_{j\ge1}2^{-j}(\int\widetilde\gamma g_j)^2$, where $(g_j)$ is dense in the unit ball of $L^1(\bR)$. This function is continuous and strictly convex on $\Omega$, so any maximizer is extreme. Taking the belief and the supporting triple as parameters, the feasible sets have a closed graph by Step~1 and the continuity of the finitely many integrals defining the constraints. Each contains $\gamma$. Since $\Omega$ is compact metrizable, the same argument as for the lottery above gives weak measurability. The continuous objective is independent of the parameters, so the measurable maximum theorem \citep[Theorem~18.19]{aliprantis2006infinite} gives a Borel maximizer. Use the representative above, assigning the lower endpoint on any exceptional signals where it still lies strictly between the endpoints. Starting at the lower endpoint of $\mathcal W^\infty(\gl)$, select a supporting triple measurably at each successive endpoint. The same payoff and incentive calculations now give an equilibrium without public randomization.

\subsection{Proof of \cref{thm:payoffs}}

Fix a prescribed profile $(\ga,\gb)$ and write 
\begin{align*}
y:= \frac{x}{s(\gb)\sqrt\D}
\end{align*}
for the standardized signal. If the large player chooses $a\in A$, the density of $y$ is $p_a(y):=f(y-c_a)$, where $c_a:=\mu(a,\gb)\sqrt\D/s(\gb)$. For a mixed action $\ga'\in\Delta(A)$, write $c_{\ga'}:=\int_A c_a\,\ga'(\diff a)$ for the mean shift and $p_{\ga'}(y):=\int_A p_a(y)\,\ga'(\diff a)$ for the signal density. Thus $p_\ga$ and $p_{\widehat\ga}$ are the densities under prescribed play conditional on the normal and commitment types, respectively. Define
\begin{align*}
\widetilde\eta_{\ga'}:=\sqrt{\frac{p_{\ga'}}{p_\ga}}-1,  
\end{align*}
which measures how switching from $\ga$ to $\ga'$ changes the density of the standardized public signal at $y$. Also define the score $q:=-f'/f$, so $I(f)=\int q^2f$. We write $\bE_p$ and $\bP_p$ for expectation and probability under density $p$. We suppress the dependence of the densities on $\gb$ and $\D$.

We first expand the square root of the density shifted by $c_{\ga'}$ and then the square root of the mixture density $p_{\ga'}$. Write $\|\cdot\|_2$ for the $L^2$ norm on $\bR$ with respect to Lebesgue measure. Let $\|\cdot\|_{2,\ga'}$ be the $L^2(\ga')$ norm on $A$: for a function $g$ on $A$,
\begin{align*}
\|g\|_{2,\alpha'}=\left(\int_A |g(a)|^2\,\alpha'(\mathrm da)\right)^{1/2}.    
\end{align*}
Throughout the following lemmas, the $O$ and $o$ bounds are uniform over the prescribed action profile, the normal type's deviation, and the current belief whenever these enter the expression.

We first prove several lemmas. \cref{lem:f} shows how the square root of the signal density changes when the noise is shifted by a small, fixed amount.

\begin{lem*}\label{lem:f}
For any $\ga'\in\Delta(A)$,
\begin{align*}
\left\|
\sqrt{f(\cdot-c_{\ga'})}-\sqrt{f}-\frac{c_{\ga'}}{2}q\sqrt{f}
\right\|_2
=o(\sqrt{\D}).
\end{align*}
\end{lem*}

\begin{proof}[Proof of \cref{lem:f}]
Since $\mu$ is bounded and $s$ is bounded away from zero, $\sup_a|c_a|\le\bar c\sqrt\D$ for some $\bar c$ independent of $\gb$. For any $\ga'\in\Delta(A)$, the fundamental theorem of calculus gives
\begin{align*}
\sqrt{f(\cdot-c_{\ga'})}-\sqrt{f}-\frac{c_{\ga'}}{2}q\sqrt{f}
=c_{\ga'}\int_0^1
\left[
(\sqrt f)'-(\sqrt f)'(\cdot-c_{\ga'}y)
\right]\diff y,
\end{align*}
and Cauchy--Schwarz gives
\begin{align*}
&\left\|
\sqrt{f(\cdot-c_{\ga'})}-\sqrt{f}-\frac{c_{\ga'}}{2}q\sqrt{f}
\right\|^2_2 \le
c_{\ga'}^2\int_0^1\diff y
\int\left|
(\sqrt f)'(x)-(\sqrt f)'(x-c_{\ga'}y)
\right|^2\diff x.
\end{align*}
Finite Fisher information gives $\|(\sqrt f)'\|_2^2=I(f)/4$. The result follows from continuity of translations in $L^2$ and $|c_{\ga'}|\le\bar c\sqrt\D$.
\end{proof}

\cref{lem:pf} shows that, to first order, a mixed action has the same effect as shifting the noise by the action’s mean shift.

\begin{lem*}\label{lem:pf}
For any $\ga'\in\Delta(A)$,
\begin{align*}
\left\|
\sqrt{p_{\ga'}}-\sqrt{f}-\frac{c_{\ga'}}{2}q\sqrt{f}
\right\|_2
=o(\sqrt{\D}).
\end{align*}
\end{lem*}

\begin{proof}[Proof of \cref{lem:pf}]
Since $\sqrt{p_{\ga'}}=\|\sqrt{f(\cdot-c_a)}\|_{2,\ga'}$ pointwise, the triangle inequality gives
\begin{align*}
\left|
\sqrt{p_{\ga'}}-
\left\|\sqrt{f}+\frac{c_a}{2}q\sqrt{f}\right\|_{2,\ga'}
\right|
\le\left\|\sqrt{f(\cdot-c_a)}-\sqrt{f}-\frac{c_a}{2}q\sqrt{f}\right\|_{2,\ga'}.
\end{align*}
Squaring both sides, integrating, and applying Tonelli's theorem gives
\begin{align*}
&\left\|
\sqrt{p_{\ga'}}-
\left\|\sqrt{f}+\frac{c_a}{2}q\sqrt{f}\right\|_{2,\ga'}
\right\|_2 \le
\left\|
\left\|\sqrt{f(\cdot-c_a)}-\sqrt{f}-\frac{c_a}{2}q\sqrt{f}\right\|_2
\right\|_{2,\ga'}
=o(\sqrt{\D}),
\end{align*}
by \cref{lem:f}.

For almost every $y\in\bR$, the score $q(y)$ is finite. Expanding the square root of $\int_A(1+c_a q(y)/2)^2\,\ga'(\diff a)$ around one and using $|c_a|\le\bar c\sqrt\D$ gives, uniformly over $\gb$ and $\ga'$,
\begin{align*}
\frac1{\sqrt{\D}}
\left[
\left\|\sqrt{f(y)}+\frac{c_a}{2}q(y)\sqrt{f(y)}\right\|_{2,\ga'}
-\sqrt{f(y)}-\frac{c_{\ga'}}2q(y)\sqrt{f(y)}
\right]=o(1).
\end{align*}
The triangle inequality also gives
\begin{align*}
&\frac1{\sqrt{\D}}
\left|
\left\|\sqrt{f(y)}+\frac{c_a}{2}q(y)\sqrt{f(y)}\right\|_{2,\ga'}
-\sqrt{f(y)}-\frac{c_{\ga'}}2q(y)\sqrt{f(y)}
\right|\\
\le&~ 
\frac{\|c_a\|_{2,\ga'}+|c_{\ga'}|}
{2\sqrt{\D}}\,|q(y)|\sqrt{f(y)}
\le\bar c\,|q(y)|\sqrt{f(y)}.
\end{align*}
Since $I(f)=\int q^2f<\infty$, the Lebesgue dominated convergence theorem gives
\begin{align*}
\left\|
\left\|\sqrt f+\frac{c_a}{2}q\sqrt f\right\|_{2,\ga'}
-\sqrt f-\frac{c_{\ga'}}2q\sqrt f
\right\|_2
=o(\sqrt{\D}).
\end{align*}
This completes the proof.
\end{proof}


\cref{lem:eta} applies \cref{lem:pf} to show that the first-order change in the square root of the likelihood ratio depends on the difference between the deviation’s mean shift and the prescribed action’s mean shift.

\begin{lem*}\label{lem:eta}
For any $\ga'\in\Delta(A)$,
\begin{align*}
\left\|
\widetilde\eta_{\ga'}\sqrt{p_\ga}
-\frac{c_{\ga'}-c_\ga}{2}q\sqrt{f}
\right\|_2=o(\sqrt{\D}).
\end{align*}
\end{lem*}

\begin{proof}[Proof of \cref{lem:eta}]
Apply \cref{lem:pf} to $\ga'$ and $\ga$ and subtract, using $\widetilde\eta_{\ga'}\sqrt{p_\ga}=\sqrt{p_{\ga'}}-\sqrt{p_\ga}$.
\end{proof}

\cref{lem:eta-product} computes the expected product of two changes in square-root likelihood ratios under prescribed play:

\begin{lem*}\label{lem:eta-product}
For any $\ga',\ga''\in\Delta(A)$,
\begin{align*}
\bE_{p_\ga}
\big[
\widetilde\eta_{\ga'}\widetilde\eta_{\ga''}
\big]
=\frac{1}{4}I(f)(c_{\ga'}-c_\ga)(c_{\ga''}-c_\ga)+o(\D).
\end{align*}
\end{lem*}

\begin{proof}[Proof of \cref{lem:eta-product}]
Apply \cref{lem:eta} to each factor in the inner product of $\widetilde\eta_{\ga'}\sqrt{p_\ga}$ and $\widetilde\eta_{\ga''}\sqrt{p_\ga}$. The leading term is $I(f)(c_{\ga'}-c_\ga)(c_{\ga''}-c_\ga)/4$. By Cauchy--Schwarz, all remaining terms are $o(\D)$.
\end{proof}

\cref{lem:eta-tail} shows that signals at which one action’s square-root likelihood ratio differs from one by more than a fixed amount contribute only $o(\Delta)$ to the expected squared change in the square-root likelihood ratio for any action.

\begin{lem*}\label{lem:eta-tail}
For every fixed $\ve>0$ and all $\ga',\ga''\in\Delta(A)$,
\begin{align*}
\bE_{p_\ga}
\left[
\mathbf 1_{\{|\widetilde\eta_{\ga'}|>\ve\}}\widetilde\eta_{\ga''}^2
\right]=o(\D).
\end{align*}
\end{lem*}

\begin{proof}[Proof of \cref{lem:eta-tail}]
The inequality
\begin{align*}
\widetilde\eta_{\ga''}^2p_\ga\le\frac{(c_{\ga''}-c_\ga)^2}{2}q^2f+2\big(\widetilde\eta_{\ga''}\sqrt{p_\ga}-\frac {c_{\ga''}-c_\ga}{2}q\sqrt{f}\big)^2
\end{align*}
gives
\begin{align*}
&\bE_{p_\ga}
\left[
\mathbf 1_{\{|\widetilde\eta_{\ga'}|>\ve\}}\widetilde\eta_{\ga''}^2
\right] \le
\frac{(c_{\ga''}-c_\ga)^2}{2}
\bE_f\left[\mathbf 1_{\{|\widetilde\eta_{\ga'}|>\ve\}}q^2
\right]
+2\left\|
\widetilde\eta_{\ga''}\sqrt{p_\ga}-\frac {c_{\ga''}-c_\ga}{2}q\sqrt{f}
\right\|_2^2.
\end{align*}
By \cref{lem:eta-product} and Markov's inequality, $\bP_{p_\ga}(|\widetilde\eta_{\ga'}|>\ve)=O(\D)$. Since $f\le 2p_\ga+2(\sqrt f-\sqrt{p_\ga})^2$, \cref{lem:pf} gives $\bP_f(|\widetilde\eta_{\ga'}|>\ve)=O(\D)$ as well. As $q^2$ is integrable under $f$, the expectation in the first term tends to zero uniformly, and its coefficient is $O(\D)$. The second term is $o(\D)$ by \cref{lem:eta}.
\end{proof}

Let $F:\bR\to\bR$ be bounded and twice continuously differentiable, with bounded first and second derivatives and uniformly continuous $F''$. Write $\eta:=\widetilde\eta_{\widehat\ga}$, and for a pure deviation $\widetilde a$ write $\eta':=\sqrt{p_{\widetilde a}/p_\ga}-1$. The log-odds increment is $\Lambda(y):=\log[p_{\widehat\ga}(y)/p_\ga(y)]=2\log(1+\eta(y))$.

\cref{lem:value-recursion} computes, to first order in $\D$, the payoff from following prescribed play for one period and receiving $F$ at the updated belief.

\begin{lem*}\label{lem:value-recursion}
For every prescribed profile $(\ga,\gb)$ and belief $\gl\in\bR$,
\begin{align*}
\begin{multlined}[12cm]
(1-\gd)u(\ga,\gb)+\gd\int F(\gl+\Lambda(y))p_\ga(y)\,\diff y-F(\gl) \\=\left(r[u(\ga,\gb)-F(\gl)]+\tfrac12\theta(\ga,\gb)^2[F''(\gl)-F'(\gl)]\right)\D+o(\D).
\end{multlined}
\end{align*}
\end{lem*}

\begin{proof}[Proof of \cref{lem:value-recursion}]
Fix $\ve\in(0,1/2]$ and let $S_\ve:=\{y:|\eta(y)|>\ve\}$. By \cref{lem:eta-tail},
\begin{align*}
&\left|\int_{S_\ve}
\Big[
F(\gl+\Lambda)-F(\gl)
-2F'(\gl)\eta
-\big(2F''(\gl)-F'(\gl)\big)\eta^2
\Big]p_\ga\right|\\
\le&~ \int_{S_\ve}
|F(\gl+\Lambda)-F(\gl)|p_\ga
+\int_{S_\ve}
|2F'(\gl)\eta|p_\ga
+\int_{S_\ve}
|2F''(\gl)-F'(\gl)|\eta^2p_\ga\\
\le&~\left[
\frac{2\sup_{\gl'}|F(\gl')|}{\ve^2}
+\frac{2|F'(\gl)|}{\ve}
+\big|2F''(\gl)-F'(\gl)\big|
\right]
\int_{S_\ve}\eta^2p_\ga \\
=&~ o(\D).
\end{align*}
On $S_\ve^c$, a Taylor expansion of $\Lambda=2\log(1+\eta)$ gives
\begin{align*}
\left|\Lambda-2\eta+\eta^2\right|
&\le C\ve\eta^2,\\
\left|\Lambda^2-4\eta^2\right|
&\le C\ve\eta^2,\\
|\Lambda|&\le4|\eta| \le 4\ve,
\end{align*}
where $C$ is independent of $\ve$, $\gl$, $\D$, and the profile. Let $\omega(t):=\sup_{|\gl'-\gl''|\le t}|F''(\gl')-F''(\gl'')|$. Uniform continuity of $F''$ gives $\omega(t)\to0$ as $t\to0$. By Taylor's theorem,
\begin{align*}
\left|
F(\gl+\Lambda)-F(\gl)
-F'(\gl)\Lambda
-\frac12F''(\gl)\Lambda^2
\right|
\le
\frac12\Lambda^2\omega(|\Lambda|)
\le
8\eta^2\omega(4\ve),
\end{align*}
so we have on $S_\ve^c$,
\begin{align*}
&\left|\int_{S^c_\ve}
\Big[
F(\gl+\Lambda)-F(\gl)
-2F'(\gl)\eta
-\big(2F''(\gl)-F'(\gl)\big)\eta^2
\Big]p_\ga\right|\\
\le&~
\begin{multlined}[t][12cm]
\int_{S^c_\ve}
\left|
F(\gl+\Lambda)-F(\gl)
-F'(\gl)\Lambda
-\frac12F''(\gl)\Lambda^2
\right|p_\ga\\
+ \int_{S^c_\ve}\left|F'(\gl)(\Lambda-2\eta+\eta^2)\right|p_\ga
+\int_{S^c_\ve}\left|\frac{1}{2}F''(\gl)(\Lambda^2-4\eta^2)\right|p_\ga
\end{multlined}\\
\le&~ 
\left[
8\omega(4\ve)
+C\ve|F'(\gl)|
+\frac{C}{2}\ve|F''(\gl)|
\right]
\int_{S^c_\ve}\eta^2p_\ga \\
=&~ O\bigl((\ve+\omega(4\ve))\D\bigr).
\end{align*}
Let $\D\to0$ and then $\ve\searrow 0$. Since $\bE_{p_\ga}[(1+\eta)^2]=1$, we have $\bE_{p_\ga}\eta=-\bE_{p_\ga}[\eta^2]/2$. Combining the two estimates with \cref{lem:eta-product} gives
\begin{align*}
\int F(\gl+\Lambda)p_\ga-F(\gl)=
\frac{1}{2}I(f)(c_{\widehat\ga}-c_\ga)^2\big[F''(\gl)-F'(\gl)\big]+o(\D).
\end{align*}
The result follows from \eqref{eq:theta}, since $I(f)(c_{\widehat\ga}-c_\ga)^2=\theta(\ga,\gb)^2\D$ and $\gd=\expo^{-r\D}=1-r\D+o(\D)$.
\end{proof}

\cref{lem:deviation-incentive} computes, to first order in $\Delta$, how a one-period deviation changes the normal type’s expected continuation value when that value is $F$ at the updated belief.

\begin{lem*}\label{lem:deviation-incentive}
For every prescribed profile $(\ga,\gb)$, belief $\gl\in\bR$, and deviation $\widetilde a\in A$,
\begin{align*}
\int
F\big(\gl+\Lambda(y)\big)
\big[p_{\widetilde a}(y)-p_\ga(y)\big]\diff y
=\theta(\ga,\gb)
\big[m(\widetilde a,\gb)-m(\ga,\gb)\big]F'(\gl)\D+o(\D).
\end{align*}
\end{lem*}

\begin{proof}[Proof of \cref{lem:deviation-incentive}]
Fix $\ve\in(0,1/2]$ and take $S_\ve$ as in the preceding proof. On $S_\ve$,
\begin{align*}
&\left|\int_{S_\ve}
\Big[
F(\gl+\Lambda)-F(\gl)
\Big](2\eta'+(\eta')^2)p_\ga
-4F'(\gl)\int_{S_\ve}\eta\eta'p_\ga
\right|\\
\le&~ 2\sup_{\gl'}|F(\gl')|
\left(
2\int_{S_\ve}|\eta'|p_\ga
+
\int_{S_\ve}(\eta')^2p_\ga
\right)
+|4F'(\gl)|\int_{S_\ve}|\eta\eta'|p_\ga \\
=&~ o(\D).
\end{align*}
Indeed, \cref{lem:eta-tail} bounds both restricted second moments by $o(\D)$, and $\int_{S_\ve}p_\ga=O(\D)$ by Markov's inequality. The Cauchy--Schwarz inequality gives the stated bounds on the restricted first and cross moments.

On $S_\ve^c$, $F(\gl+\Lambda)-F(\gl)=2F'(\gl)\eta+O(\eta^2)$, so
\begin{align*}
\left|F(\gl+\Lambda)-F(\gl)-2F'(\gl)\eta\right|
\le C\ve|\eta|,\quad
\left|F(\gl+\Lambda)-F(\gl)\right|
\le C\ve,
\end{align*}
where $C$ is independent of $\ve$, $\gl$, $\D$, and the profile. Therefore,
\begin{align*}
&\left|2\int_{S^c_\ve}
\Big[
F(\gl+\Lambda)-F(\gl)-2F'(\gl)\eta
\Big]\eta'p_\ga
+\int_{S^c_\ve}
\Big[
F(\gl+\Lambda)-F(\gl)
\Big](\eta')^2p_\ga
\right|\\
\le&~ C\ve
\left(
\int|\eta\eta'|p_\ga
+
\int(\eta')^2p_\ga
\right) \\
=&~ O(\ve\D),
\end{align*}
where the last bound follows from \cref{lem:eta-product} and the Cauchy--Schwarz inequality, with a constant independent of $\ve$.

Let $\D\to0$ and then $\ve\searrow 0$. Since $p_{\widetilde a}-p_\ga=(2\eta'+(\eta')^2)p_\ga$ has integral zero, \cref{lem:eta-product} gives
\begin{align*}
\int
F(\gl+\Lambda)
\big(p_{\widetilde a}-p_\ga\big)=I(f)(c_{\widehat\ga}-c_\ga)(c_{\widetilde a}-c_\ga)F'(\gl)+o(\D).
\end{align*}
The result follows from \eqref{eq:theta}.
\end{proof}

\cref{lem:continuation-loss} shows that if a bounded, nonnegative continuation loss has expectation $O(\Delta)$ under prescribed play, any one-period deviation changes its expectation by only $o(\Delta)$.

\begin{lem*}\label{lem:continuation-loss}
Let $\ell_\D:\bR\to[0,\bar\ell]$ be measurable, with $\bar\ell$ fixed. If $\int\ell_\D p_\ga=O(\D)$ uniformly, then
\begin{align*}
\sup_{\widetilde a\in A}\left|\int\ell_\D(y)[p_{\widetilde a}(y)-p_\ga(y)]\,\diff y\right|=o(\D).
\end{align*}
\end{lem*}

\begin{proof}[Proof of \cref{lem:continuation-loss}]
Fix $\ve\in(0,1/2]$ and now put $S_\ve:=\{y:|\eta'(y)|>\ve\}$. Then
\begin{align*}
&\left|
\int_{S_\ve^c}\ell_\D(2\eta'+(\eta')^2)p_\ga
\right|
\le
(2\ve+\ve^2)
\int\ell_\D p_\ga
=
(2\ve+\ve^2)O(\D)\\
&\left|
\int_{S_\ve}\ell_\D(2\eta'+(\eta')^2)p_\ga
\right|
\le
\bar\ell\left(\frac2\ve+1\right)
\int_{S_\ve}(\eta')^2p_\ga
=o(\D).
\end{align*}
The second bound follows from \cref{lem:eta-tail}. Since $p_{\widetilde a}-p_\ga=(2\eta'+(\eta')^2)p_\ga$, take the supremum over $\widetilde a$, divide by $\D$, let $\D\to0$, and then let $\ve \searrow 0$.
\end{proof}

With the lemmas in place, we complete the proof of \cref{thm:payoffs}. In log-odds, the boundary conditions of \citet[Proposition~C.2]{faingold2011reputation} give $V(\pm\infty)=u(\psi(\pm\infty,0))$ and $V',V''\to0$ at both ends. Indeed, if $U(\phi)=V(\gl(\phi))$, then $V'=\phi(1-\phi)U'$ and $V''=\phi^2(1-\phi)^2 U''+(1-2\phi)V'$, and both scaled derivatives of $U$ vanish at the endpoints. Hence $V,V',V''$ are bounded and $V''$ is uniformly continuous, so \cref{lem:value-recursion} and \cref{lem:deviation-incentive} apply with $F=V$.

Let $M_\D$ be the largest payoff excess defined in the main text. Suppose that $M_\D>\ve$ for some $\ve>0$ along a sequence $\D\to0$. At each such period length, choose $h_\D$, $\gl_\D$, and $w_\D$ as in \eqref{eq:wDelta}, with $h_\D$ including the current realization of public randomization and prescribed profile $(\ga,\gb)$. Let $\gamma(y)$ be the continuation payoff after signal $y$. The continuation after signal $y$ is an equilibrium at the updated belief $\gl'_\D(y)=\gl_\D+\Lambda(y)$, so $\ell_\D(y):=V(\gl'_\D(y))+M_\D-\gamma(y)\ge0$. Since stage payoffs and $V$ are bounded, $\ell_\D$ has a uniform upper bound.

We proceed in three steps.

\paragraph{Step 1. Bound the expected continuation loss.} The payoff recursion gives $w_\D=(1-\gd)u(\ga,\gb)+\gd\int\gamma p_\ga$. Substitute the definition of $\ell_\D$ and use \eqref{eq:wDelta} and \cref{lem:value-recursion} to obtain
\begin{align}
&~ (1-\gd)M_\D+\gd\int\ell_\D p_\ga\nonumber\\
\le&~  (1-\gd)u(\ga,\gb)+\gd\int V(\gl'_\D(y))p_\ga(y)\,\diff y-V(\gl_\D)+\D^2\nonumber\\
=&~ \left(r[u(\ga,\gb)-V(\gl_\D)]+\tfrac12\theta(\ga,\gb)^2[V''(\gl_\D)-V'(\gl_\D)]\right)\D+o(\D).\label{G_barV>0}
\end{align}
All terms in parentheses are bounded. Since $M_\D>0$, it follows that $\int\ell_\D p_\ga=O(\D)$.

\paragraph{Step 2. Check the auxiliary incentive condition.} For each deviation $\widetilde a\in A$, the normal type's one-period incentive constraint gives
\begin{align*}
(1-\gd)[u(\ga,\gb)-u(\widetilde a,\gb)]
&\ge\gd\int \gamma(y)[p_{\widetilde a}(y)-p_\ga(y)]\,\diff y\\
&=\gd\int [V(\gl'_\D(y))-\ell_\D(y)][p_{\widetilde a}(y)-p_\ga(y)]\,\diff y.
\end{align*}
Apply \cref{lem:continuation-loss} to $\ell_\D$ and \cref{lem:deviation-incentive} to $V$. Since $(1-\gd)/\D\to r$, the incentive constraint implies, uniformly over $\widetilde a$,
\begin{align*}
u(\widetilde a,\gb)-u(\ga,\gb)
+\frac{V'(\gl_\D)}{r}\theta(\ga,\gb)[m(\widetilde a,\gb)-m(\ga,\gb)]\le o(1).
\end{align*}

\paragraph{Step 3. Pass to the limit.} By compactness of $\Delta(A) \times \Delta(B)$, pass to a subsequence along which $(\ga,\gb)$ converges weakly to $(\ga^\star,\gb^\star)$ and $\gl_\D\to\gl^\star\in\overline\bR$. The small players' best-response condition has a closed graph by continuity. Step 2 and continuity of $V'$ give the normal type's auxiliary incentive condition at weight $V'(\gl^\star)/r$, with weight zero at either endpoint. By \cref{ass:FSconditions}, $(\ga^\star,\gb^\star)=\psi_{\gl^\star,V}$. Hence the expression in parentheses in \eqref{G_barV>0} tends to zero by \eqref{eq:FSvalue} and the endpoint conditions. Dividing \eqref{G_barV>0} by $\D$ and using $\ell_\D\ge0$ gives $rM_\D\le o(1)$, contradicting $M_\D>\ve$.

For the lower bound, let $N_\D:=\sup_{\gl\in\bR}\sup_{w\in\mathcal E_\D(\gl)}[V(\gl)-w]$. If $N_\D>\ve$ along a sequence, choose a history and a payoff satisfying $V(\gl_\D)-w_\D\ge N_\D-\D^2$. Now write $\gamma(y)=V(\gl'_\D(y))-N_\D+\ell_\D(y)$, where $\ell_\D$ is a nonnegative bounded reward. The payoff recursion gives \eqref{G_barV>0} with $N_\D$ on the left and the negative of the expression in parentheses on the right. In particular, $\int\ell_\D p_\ga=O(\D)$. The sign of $\ell_\D$ in the incentive constraint is reversed, but \cref{lem:continuation-loss} bounds the absolute change in its expectation, so Step 2 gives the same auxiliary incentive condition. Step 3 again gives a zero limit for the expression in parentheses, contradicting $N_\D>\ve$. Together the two bounds prove \cref{thm:payoffs}.

\subsection{Proof of \cref{thm:beliefs}}

Fix the prior $\gl_0$ and an equilibrium $\gs^\D\in\Sigma_\D(\gl_0)$ for each $\D$. Write $N_t:=\lfloor t/\D\rfloor$ and suppress the superscript $\D$ when no confusion arises. All probabilities and expectations condition on the normal type. Write $\bE_n$, $\bP_n$, and $\bVar_n$ for expectation, probability, and variance conditional also on the public history $h_n$, including the current realization of public randomization. At this history the prescribed profile $(\ga_n,\gb_n)$ and $\theta_n:=\theta(\ga_n,\gb_n)$ are known. The period-$n$ signal determines the log-odds increment $\Lambda_n:=\gl_{n+1}-\gl_n$. By Bayes' rule, $\eta_n:=\expo^{\Lambda_n/2}-1$ is $\sqrt{p_{\widehat\ga}(y)/p_{\ga_n}(y)}-1$ evaluated at the observed standardized signal $y$.

Applying \cref{lem:eta-product} and \cref{lem:eta-tail} to the commitment action gives
\begin{align}
\bE_n[\eta_n^2]&=\tfrac14\theta_n^2\D+o(\D),\nonumber\\
\bE_n[\eta_n]&=-\tfrac12\bE_n[\eta_n^2]=-\tfrac18\theta_n^2\D+o(\D),\nonumber\\
\bE_n\!\left[\eta_n^2\mathbf 1_{\{|\eta_n|>\ve\}}\right]&=o(\D)\qquad\text{for every fixed }\ve>0.\label{eta_n}
\end{align}
The second line uses $\bE_n[(1+\eta_n)^2]=1$. Here and below, the $o(\D)$ terms are uniform over periods and histories. For every fixed $T>0$, \eqref{eq:behaviorconvergence} also gives
\begin{align}
\bE_{\gs^\D}\!\left[\int_0^T\left|\theta_{N_s}^2-\theta(\psi_{\gl_{N_s},V})^2\right|\diff s\,\middle|\,\xi^0\right]\to0.\label{theta&theta^V}
\end{align}
Indeed, for $n\D\le T$, the discount weight $(1-\gd)\gd^n$ is at least $(1-\gd)\expo^{-rT}$, and $(1-\gd)/\D\to r$. Thus \eqref{eq:behaviorconvergence} implies that the expected integral of the distance from the FS prescription on $[0,T]$ tends to zero. Since $\theta^2$ is bounded and uniformly continuous on the compact set of action profiles, the same holds for the difference in \eqref{theta&theta^V}.

To apply the diffusion-approximation theorem, let $\chi:\bR\to\bR$ be continuous with compact support and equal to the identity on $[-1,1]$. We compute the conditional mean and variance of the truncated increment $\chi(\Lambda_n)$ and then bound the probability of a large untruncated increment. Fix $0<\ve\le1/4$ and let $S_\ve:=\{|\eta_n|>\ve\}$. On $S_\ve$, \eqref{eta_n} gives
\begin{align*}
\bE_n\!\left[(1+|\eta_n|+\eta_n^2)\mathbf 1_{S_\ve}\right]
&\le(\ve^{-2}+\ve^{-1}+1)\bE_n\!\left[\eta_n^2\mathbf 1_{S_\ve}\right]=o(\D).
\end{align*}
Since $\chi$ is bounded, the truncated first and second moments on $S_\ve$ are also $o(\D)$. On $S_\ve^c$, $|\Lambda_n|=|2\log(1+\eta_n)|<1$, so Taylor expansion gives
\begin{align*}
\chi(\Lambda_n)&=2\eta_n-\eta_n^2+O(\ve\eta_n^2),\\
\chi(\Lambda_n)^2&=4\eta_n^2+O(\ve\eta_n^2).
\end{align*}
The constants in the two Taylor bounds are independent of $\ve\le1/4$. Taking conditional expectations, using \eqref{eta_n}, and letting $\ve\searrow 0$ after $\D\to0$ gives
\begin{align}
\bE_n[\chi(\Lambda_n)]&=-\tfrac12\theta_n^2\D+o(\D),\nonumber\\
\bE_n[\chi(\Lambda_n)^2]&=\theta_n^2\D+o(\D).\label{Lambda moments}
\end{align}
The squared conditional mean is $O(\D^2)$, so the second line holds for the conditional variance as well. The uniform remainders in \eqref{Lambda moments} therefore give
\begin{align*}
\sum_{n<N_t}\bE_n[\chi(\Lambda_n)]&=-\tfrac12\sum_{n<N_t}\theta_n^2\D+o(1),\\
\sum_{n<N_t}\bVar_n(\chi(\Lambda_n))&=\sum_{n<N_t}\theta_n^2\D+o(1),
\end{align*}
uniformly over $t\in[0,T]$. Moreover,
\begin{align*}
\sup_{t\le T}\left|\sum_{n<N_t}\theta_n^2\D-\int_0^t\theta(\psi_{\gl_{N_s},V})^2\diff s\right|
&\le\int_0^T\left|\theta_{N_s}^2-\theta(\psi_{\gl_{N_s},V})^2\right|\diff s+C\D.
\end{align*}
The term $C\D$ bounds the integral over the last incomplete period, since $\theta^2$ is bounded. By \eqref{theta&theta^V} and Markov's inequality, the right side tends to zero in probability. Combining these estimates yields
\begin{align*}
\sup_{t\le T}\left|\sum_{n<N_t}\bE_n[\chi(\Lambda_n)]+\tfrac12\int_0^t\theta(\psi_{\gl_{N_s},V})^2\diff s\right|&\to0,\\
\sup_{t\le T}\left|\sum_{n<N_t}\bVar_n(\chi(\Lambda_n))-\int_0^t\theta(\psi_{\gl_{N_s},V})^2\diff s\right|&\to0
\end{align*}
in probability, conditional on the normal type.

Finally, for any fixed $\ve>0$, $|\Lambda_n|>\ve$ implies $|\eta_n|>\min\{\expo^{\ve/2}-1,1-\expo^{-\ve/2}\}$. The last line of \eqref{eta_n} and Markov's inequality therefore give $\bP_n(|\Lambda_n|>\ve)=o(\D)$ uniformly over periods and histories. Hence $\sum_{n<N_T}\bP_n(|\Lambda_n|>\ve)\le N_T o(\D)\to0$.

The initial log-odds are $\gl_0$ for every $\D$. Under \cref{ass:FSconditions}, the coefficients of \eqref{eq:FSbelief} are bounded and locally Lipschitz in $\gl$, since $V$ is twice continuously differentiable and the auxiliary equilibrium prescription is locally Lipschitz in $(\phi,V'/r)$. Thus the equation has a unique solution in law. The diffusion-approximation theorem of \citet{ispany2010note} now gives convergence in distribution of $(\gl^\D_{N_t})_{t\ge0}$ to this solution in the Skorokhod $J_1$ topology.

\subsection{Proof of \cref{thm:commitment}}

Fix a sequence of period lengths $\D\to0$, priors $\gl_0^\D\in\bR$, and equilibria $\gs^\D\in\Sigma_\D(\gl_0^\D)$. Write $N_t:=\lfloor t/\D\rfloor$, $\Lambda_n:=\gl_{n+1}-\gl_n$, and $\theta_n:=\theta(\ga_n,\gb_n)$. We suppress the superscript $\D$ on actions and subsequent beliefs. As in the proof of \cref{thm:beliefs}, $\bE_n$, $\bP_n$, and $\bVar_n$ condition on the normal type and on the public history through the current draw. Write $\bar\theta$ for a bound on $|\theta|$. By the endpoint conditions used in the proof of \cref{thm:payoffs}, $V'(\gl)\to0$ as $\gl\to\pm\infty$. Thus $\psi_{\gl,V}\to\psi_{\pm\infty,V}:=\psi(\pm\infty,0)$ by \cref{ass:FSconditions}(b). Write $\theta_\pm:=\theta(\psi_{\pm\infty,V})$.

We proceed in three steps. We first allow the prior in \cref{thm:beliefs} to vary with the period length. We then use Bayes' rule to transfer the behavior bound to histories generated by the commitment type. The same change of measure identifies the belief dynamics on those histories.

\paragraph{Step 1. Allow the initial belief to vary.} Under the normal type, define $X_t^\D:=\gl_{N_t}-\gl_0^\D$. Centering the log-odds at their initial value lets us also consider priors tending to either endpoint.

\begin{lem*}\label{lem:movingpriors}
Suppose that $\gl_0^\D\to\gl_0\in\overline\bR$. Conditional on $\xi^0$, $X^\D$ converges in distribution in $D(\bR_+,\bR)$ to a process $\Xi$ with continuous paths. If $\gl_0\in\bR$, then $\Xi_t=\gl_t-\gl_0$, where $(\gl_t)_{t\ge0}$ solves \eqref{eq:FSbelief} starting from $\gl_0$. If $\gl_0=\pm\infty$, then $\Xi_t=-\tfrac12\theta_\pm^2t+\theta_\pm Z_t$, where $Z$ is a standard Brownian motion. In either case, $\bE[\expo^{\Xi_T}]=1$ for every $T>0$.
\end{lem*}
\begin{proof}[Proof of \cref{lem:movingpriors}]
Fix $T>0$ and let $\chi$ be the truncation function in the proof of \cref{thm:beliefs}. By \eqref{Lambda moments} and the large-increment estimate in that proof, uniformly over histories,
\begin{align*}
\bE_n[\chi(\Lambda_n)]&=-\tfrac12\theta_n^2\D+o(\D),\\
\bVar_n(\chi(\Lambda_n))&=\theta_n^2\D+o(\D),\\
\bP_n(|\Lambda_n|>\ve)&=o(\D)\qquad\text{for every fixed }\ve>0.
\end{align*}
Moreover, \cref{thm:behavior} is uniform over priors. Thus the comparison in \eqref{theta&theta^V} applies along the present sequence and gives
\begin{align}
\sup_{t\le T}\left|\sum_{n<N_t}\theta_n^2\D-\int_0^t\theta(\psi_{\gl_{N_s},V})^2\diff s\right|\to0
\label{eq:movingmoments}
\end{align}
in probability. The last incomplete period changes the expression by at most $\bar\theta^2\D$.

If $\gl_0$ is finite, these are the same estimates as in the proof of \cref{thm:beliefs}. The initial-condition hypothesis in the diffusion-approximation theorem of \citet{ispany2010note} holds because $\gl_0^\D\to\gl_0$. Hence $(\gl_{N_t})_{t\ge0}$ converges to the solution of \eqref{eq:FSbelief} starting from $\gl_0$. Subtracting $\gl_0^\D$ gives the stated limit for $X^\D$.

If $\gl_0=+\infty$, we first bound the change in log-odds over $[0,T]$. The probability of any increment larger than one in absolute value is at most $N_T o(\D)$, which tends to zero. On the complementary event, each increment equals its truncation. The sum of the truncated increments is the sum of their conditional means plus a martingale. The absolute value of the first sum through any $n\le N_T$ is at most $\tfrac12\bar\theta^2T+o(1)$. The martingale's expected square at $N_T$ is the sum of the expected conditional variances, at most $\bar\theta^2T+o(1)$. Doob's inequality therefore implies that $\sup_{t\le T}|X_t^\D|$ is bounded in probability. Since $\gl_0^\D\to+\infty$, the smallest log-odds on $[0,T]$ tend to $+\infty$ in probability. Continuity of the FS prescription at this endpoint and \eqref{eq:movingmoments} now give $\sup_{t\le T}|\sum_{n<N_t}\theta_n^2\D-\theta_+^2t|\to0$ in probability. Applying the same diffusion approximation to $X^\D$, which starts at zero, gives the limit $-\tfrac12\theta_+^2t+\theta_+Z_t$. At the other endpoint, the same bound on $\sup_{t\le T}|X_t^\D|$ implies that the largest log-odds tend to $-\infty$ in probability, giving the result with $\theta_-$.

In all three cases, write $\theta_t=\theta(\psi_{\gl_t,V})$ at a finite prior and $\theta_t=\theta_\pm$ at the corresponding endpoint. Then $\Xi_t=\int_0^t\theta_s\diff Z_s-\tfrac12\int_0^t\theta_s^2\diff s$. Since $|\theta_t|\le\bar\theta$, Novikov's condition holds on $[0,T]$, so $\expo^{\Xi_t}$ is a martingale with initial value one.
\end{proof}

\paragraph{Step 2. Transfer the behavior bound to the commitment type.} Fix $T>0$ and write $N:=N_T$. On the public history through the first $N$ signals, the likelihood ratio of the commitment type relative to the normal type has mean one under the normal type. The next lemma shows that events whose probabilities tend to zero under the normal type also have probabilities tending to zero under the commitment type.

\begin{lem*}\label{lem:contiguity}
Suppose that $\gl_0^\D\to\gl_0\in\overline\bR$. Let $\mathcal F_N$ be generated by the realization of public randomization and signals in periods $0,\ldots,N-1$, and write $L_N:=\expo^{\gl_N-\gl_0^\D}$.
\begin{enumerate}[label=\textnormal{(\alph*)}]
\item On $\mathcal F_N$, the distribution under $\widehat\xi$ has density $L_N$ with respect to the distribution under $\xi^0$.
\item If $G_\D$ is $\mathcal F_N$-measurable and uniformly bounded, then $\bE_{\gs^\D}[|G_\D|\mid\xi^0]\to0$ implies $\bE_{\gs^\D}[|G_\D|\mid\widehat\xi]\to0$.
\item For every bounded continuous function $g$ on $D([0,T],\bR)$,
\begin{align*}
\bE_{\gs^\D}[g(X^\D)\mid\widehat\xi]\to\bE[g(\Xi)\expo^{\Xi_T}],
\end{align*}
where both paths are restricted to $[0,T]$ and $\Xi$ has the law in \cref{lem:movingpriors}.
\end{enumerate}
\end{lem*}
\begin{proof}[Proof of \cref{lem:contiguity}]
After the realization of public randomization in period $n$, the next signal has density $p_{\widehat\ga}$ under the commitment type and $p_{\ga_n}$ under the normal type, both evaluated at the same aggregate $\gb_n$. The densities are positive, and Bayes' rule gives $\Lambda_n=\log[p_{\widehat\ga}(y_n)/p_{\ga_n}(y_n)]$. The public randomization is independent of types. Multiplying the signal likelihood ratios over $n<N$ gives $L_N$, proving (a).

Under $\xi^0$, \cref{lem:movingpriors} gives $L_N=\expo^{X_T^\D}\Rightarrow\expo^{\Xi_T}$. Both sides have mean one, by (a) and \cref{lem:movingpriors}, respectively. Thus $(L_N)$ is uniformly integrable \citep[Theorem~3.6]{billingsley1999convergence}. If $|G_\D|\le C$, then for every $K>0$,
\begin{align*}
\bE_{\gs^\D}[|G_\D|\mid\widehat\xi]
&=\bE_{\gs^\D}[L_N|G_\D|\mid\xi^0]\\
&\le K\bE_{\gs^\D}[|G_\D|\mid\xi^0]+C\bE_{\gs^\D}[L_N\mathbf 1_{\{L_N>K\}}\mid\xi^0].
\end{align*}
The first term tends to zero for fixed $K$, and the second tends to zero uniformly as $K\to\infty$. This proves (b). For (c), continuity of the limiting paths gives joint convergence of $(X^\D,L_N)$ to $(\Xi,\expo^{\Xi_T})$ under $\xi^0$. Since $g$ is bounded and continuous and $(L_N)$ is uniformly integrable, the expectations of $g(X^\D)L_N$ converge as well \citep[Theorem~3.5]{billingsley1999convergence}. Part (a) identifies these expectations with the left side of (c). Thus (b) gives contiguity of the laws under $\widehat\xi$ with respect to those under $\xi^0$, and (c) gives the path-space version of the change-of-measure formula in \citet[Theorem~6.6]{vandervaart1998asymptotic}.
\end{proof}

To prove part (a) of the theorem uniformly, take any sequence of priors and equilibria and pass to a subsequence along which the priors converge in $\overline\bR$. Write $d_n:=\diff((\ga_n,\gb_n),\psi_{\gl_n,V})$ and let $\bar d$ bound the metric. The discounted sum $G_\D:=(1-\gd)\sum_{n<N}\gd^n d_n$ is $\mathcal F_N$-measurable and bounded by $\bar d$. Its expectation under the normal type tends to zero by \cref{thm:behavior}, so its expectation under the commitment type tends to zero by \cref{lem:contiguity}(b). The remaining discount weight is $\gd^N\to\expo^{-rT}$. Thus the limit superior of the full expected discounted distance along this subsequence is at most $\bar d\expo^{-rT}$. Letting $T\to\infty$ gives zero. A sequence along which the distance stays bounded away from zero would have such a subsequence, proving uniformity.

\paragraph{Step 3. Identify belief dynamics under the commitment type.} We give the result for varying priors, as the payoff comparisons below also use it.

\begin{lem*}\label{lem:commitmentbeliefs}
Suppose that $\gl_0^\D\to\gl_0\in\overline\bR$. Conditional on $\widehat\xi$, if $\gl_0\in\bR$, then $(\gl_{N_t})_{t\ge0}$ converges in distribution in $D(\bR_+,\bR)$ to the solution of \eqref{eq:FSbelief1} starting from $\gl_0$. If $\gl_0=\pm\infty$, then $X^\D$ converges in distribution to $(\tfrac12\theta_\pm^2t+\theta_\pm \widehat Z_t)_{t\ge0}$, where $\widehat Z$ is a standard Brownian motion.
\end{lem*}

\begin{proof}[Proof of \cref{lem:commitmentbeliefs}]
Fix $T>0$. By \cref{lem:contiguity}(c), the limiting law of $X^\D$ under $\widehat\xi$ is the law of $\Xi$ on $[0,T]$ weighted by $\expo^{\Xi_T}$. In the notation of \cref{lem:movingpriors}, this density is the stochastic exponential of $\int_0^T\theta_s\diff Z_s$. By Girsanov's theorem \citep[Section~3.5]{karatzas1991brownian}, $\widehat Z_t:=Z_t-\int_0^t\theta_s\diff s$ is Brownian motion under the new measure. Substitution gives
\begin{align*}
\diff\Xi_t=-\tfrac12\theta_t^2\diff t+\theta_t\diff Z_t
=\tfrac12\theta_t^2\diff t+\theta_t\diff\widehat Z_t.
\end{align*}
At a finite limiting prior, adding back $\gl_0$ gives \eqref{eq:FSbelief1}. Its coefficients are bounded and locally Lipschitz for the same reason as those of \eqref{eq:FSbelief}, so its solution is unique in law. At either endpoint $\theta_t=\theta_\pm$, which gives the stated law for the centered process. The convergence holds on each $[0,T]$, and the limiting paths are continuous, so it holds in $D(\bR_+,\bR)$ \citep[Theorem~16.7]{billingsley1999convergence}.
\end{proof}

Taking $\gl_0^\D=\gl_0\in\bR$ in \cref{lem:commitmentbeliefs} proves part (b) of the theorem.

\subsection{Proof of \cref{thm:commitmentpayoffs}}

We first compare a discounted payoff that depends only on the public belief across the discrete-time and FS belief processes. The comparison is uniform over initial beliefs and applies under either type. We will also use it in the proof of \cref{thm:small-player-payoffs}.

\begin{lem*}\label{lem:discountedbeliefs}
Suppose that \cref{ass:FSconditions} holds. Fix a type $\xi\in\{\xi^0,\widehat\xi\}$ and a continuous function $g:\overline\bR\to\bR$. Write $G_\xi(\gl):=\bE_\gl[\int_0^\infty r\expo^{-rt}g(\gl_t)\diff t]$, where the expectation is under $\xi$ and beliefs follow \eqref{eq:FSbelief} for $\xi=\xi^0$ and \eqref{eq:FSbelief1} for $\xi=\widehat\xi$. Then
\begin{align*}
\lim_{\D\to0}\sup_{\gl_0\in\bR}\sup_{\gs\in\Sigma_\D(\gl_0)}
\left|\bE_\gs\!\left[(1-\gd)\sum_{n=0}^\infty\gd^ng(\gl_n)\,\middle|\,\xi\right]-G_\xi(\gl_0)\right|=0.
\end{align*}
\end{lem*}

\begin{proof}[Proof of \cref{lem:discountedbeliefs}]
Take any sequence of period lengths, priors, and equilibria with $\D\to0$. Passing to a subsequence, the initial log-odds $\gl_0^\D$ converge to some $\gl_0\in\overline\bR$. Since $(1-\gd)\gd^n=\int_{n\D}^{(n+1)\D}r\expo^{-rt}\diff t$, the discrete-time sum is exactly the discounted integral of $g(\gl_{N_t})$. Fix $T>0$. The two integrals after $T$ differ in expectation by at most $2\|g\|_\infty\expo^{-rT}$. We compare the integrals up to $T$.

If $\gl_0\in\bR$, the discrete-time belief path converges in distribution to the FS belief path starting from $\gl_0$, by \cref{lem:movingpriors} under the normal type and \cref{lem:commitmentbeliefs} under the commitment type. The FS belief paths starting from $\gl_0^\D$ converge to the same law, since the coefficients of each FS equation are bounded and locally Lipschitz. The limit paths are continuous, and convergence to a continuous path in the Skorokhod $J_1$ topology is uniform on $[0,T]$. The map $x\mapsto\int_0^T r\expo^{-rt}g(x_t)\diff t$ is therefore continuous at these paths. Since it is bounded, its expectations under both laws have the same limit.

If $\gl_0=+\infty$, \cref{lem:movingpriors} under the normal type and \cref{lem:commitmentbeliefs} under the commitment type imply that $\sup_{t\le T}|\gl_{N_t}-\gl_0^\D|$ is bounded in probability. The same holds for the FS process starting from $\gl_0^\D$. Indeed, its drift has absolute value at most $\bar\theta^2/2$, and its martingale part has quadratic variation at most $\bar\theta^2T$, so Doob's inequality bounds its maximum on $[0,T]$. Thus the smallest log-odds over $[0,T]$ tend to $+\infty$ in probability under both laws. By continuity of $g$ at $+\infty$ and boundedness, both expected integrals converge to $(1-\expo^{-rT})g(+\infty)$. At $\gl_0=-\infty$, the largest log-odds tend to $-\infty$ in probability, and the same argument gives $(1-\expo^{-rT})g(-\infty)$.

The expected integrals up to $T$ therefore have the same limit along the subsequence in every case. Letting $T\to\infty$ proves the lemma, since any sequence violating the uniform bound would have a subsequence of this form.
\end{proof}

Fix a public history $h_n$ with belief $\gl_n$. Its continuation is an equilibrium at $\gl_n$, so relabel the current period as zero and write $\gl$ for that belief. Let $\gb^V_{\gl'}$ be the small players' aggregate in $\psi_{\gl',V}$. The commitment type plays $\widehat\ga$ in both models. Thus, in period $k$, replacing the prescribed profile by the FS profile at the same belief changes his stage payoff by $|u(\widehat\ga,\gb_k)-u(\widehat\ga,\gb^V_{\gl_k})|$. By continuity and compactness, for each $\ve>0$ there is $\rho>0$ such that this difference is at most $\ve$ whenever $\diff((\ga_k,\gb_k),\psi_{\gl_k,V})<\rho$. At all other histories the difference is at most $2\|u\|_\infty$. By \cref{thm:commitment}(a), the expected discounted share of these histories tends to zero uniformly. Letting $\ve\searrow0$, we obtain
\begin{align*}
\left|\widehat W_\D(\gs,h_0)-
\bE_\gs\!\left[(1-\gd)\sum_{k=0}^\infty\gd^k u(\widehat\ga,\gb^V_{\gl_k})\,\middle|\,\widehat\xi,h_0\right]\right|\to0
\end{align*}
uniformly over continuation equilibria and their initial beliefs. The function $g(\gl'):=u(\widehat\ga,\gb^V_{\gl'})$ is continuous on $\overline\bR$, with the endpoint prescriptions defined in the proof of \cref{thm:commitment}. For this $g$ and $\xi=\widehat\xi$, $G_\xi(\gl)=\widehat V(\gl)$ by definition. Applying \cref{lem:discountedbeliefs} to the expectation in the display proves the claimed bound at every public history.

\subsection{Proof of \cref{thm:small-player-payoffs}}

Fix a type $\xi$ and a public history. Relabel the current period as zero and write $\gl$ for the belief at that history. In period $k$, the normal type's prescribed action is $\ga_k$ and the distribution of the small players' actions is $\gb_k$. Thus the average over small players of the absolute difference between their stage payoffs conditional on $\xi$ and the FS stage payoff at the same belief is
\begin{align*}
\int_B\left|v_\xi(\ga_k,b,\gb_k)-\bar v_\xi(\psi_{\gl_k,V})\right|\gb_k(\diff b).
\end{align*}
At the FS profile this integral is zero. Indeed, the FS aggregate puts probability one on a common action, and $\bar v_\xi(\psi_{\gl_k,V})$ is the stage payoff from that action conditional on $\xi$. The integral is continuous in the belief and the profile, including at the endpoint beliefs. Hence, for each $\ve>0$, there exists $\rho>0$ such that the integral is at most $\ve$ whenever $\diff((\ga_k,\gb_k),\psi_{\gl_k,V})<\rho$. At the remaining histories it is at most $2\|v\|_\infty$. Their expected discounted share tends to zero uniformly by \cref{thm:behavior} under $\xi^0$ and by \cref{thm:commitment}(a) under $\widehat\xi$. Letting $\ve\searrow0$, the expected discounted average of the integral tends to zero uniformly under either type.

Write $g(\gl'):=\bar v_\xi(\psi_{\gl',V})$. For each small player, the absolute difference between two expected discounted payoffs is bounded by the expected discounted sum of the absolute stage-payoff differences. The stage-payoff error is jointly measurable in $i$ and the public history. Tonelli's theorem therefore lets us integrate its absolute value over $i$ before taking the discounted sum and the expectation. Since $\gb_k$ is the distribution of $b_k^i$, we obtain
\begin{align*}
\begin{multlined}[t][13cm]
\int_0^1\left|W_\D^i(\gs,h_0;\xi)-
\bE_\gs\!\left[(1-\gd)\sum_{k=0}^\infty\gd^k g(\gl_k)\,\middle|\,\xi,h_0\right]\right|\diff i \\
\le\bE_\gs\!\left[(1-\gd)\sum_{k=0}^\infty\gd^k
\int_B|v_\xi(\ga_k,b,\gb_k)-g(\gl_k)|\gb_k(\diff b)\,\middle|\,\xi,h_0\right]\!.
\end{multlined}
\end{align*}
The right side tends to zero by the preceding argument. Since $g$ is continuous on $\overline\bR$, \cref{lem:discountedbeliefs} shows that the expectation on the left converges uniformly to $V^S(\gl;\xi)$. This proves the displayed limit in the theorem. Both comparisons apply to every continuation equilibrium at its current belief, giving uniformity over public histories. Finally, the share of small players whose absolute payoff error exceeds $\ve$ is at most the integral of the absolute error divided by $\ve$. This proves the last claim.

The same comparison holds for jointly measurable mixed prescriptions if the realized aggregate at each history is the population average of the prescribed distributions. For player $i$, bound the absolute error in her expected stage payoff by integrating $|v_\xi(\ga_k,b,\gb_k)-g(\gl_k)|$ against her mixed action. Averaging over $i$ gives the same integral against $\gb_k$ as in the display above.

\section{Omitted details for \cref{sec:implications}}\label{app:computation}

This section describes the two recursive algorithms in \cref{sec:implications}.\footnote{Implementing either algorithm requires discretizing beliefs, signals, and actions, and the bounds remain valid if the computation also bounds the discretization errors.} For payoffs, the recursion of \citet{abreu1990toward}, as extended in the proof of \cref{thm:existence}, yields nested intervals that contain the equilibrium payoff set $\mathcal E_\D(\gl)$. At each belief $\gl$, it replaces the current interval with the interval between the smallest and largest payoffs $(1-\gd)u(\ga,\gb)+\gd\,\bE_{y \sim (\ga,\gb)}[\gamma(y)]$ over action profiles $(\ga,\gb)$ and continuation payoffs $\gamma(y)$ such that $\gb$ aggregates the small players' best responses to $\phi(\gl)\widehat\ga+(1-\phi(\gl))\ga$, each $\gamma(y)$ lies in the current interval at the updated belief $\gl'_\D(y)$, and each action in the support of $\ga$ maximizes $(1-\gd)u(a,\gb)+\gd\,\bE_{y \sim (a,\gb)}[\gamma(y)]$ over $A$. Since every iterate contains $\mathcal E_\D(\gl)$, stopping at any iterate gives a valid bound on the payoff error.

Predictions of play can be bounded similarly, with the normal type's continuation payoff as a second state variable, as in the promised-utility approach (\citealp{spear1987repeated}; \citealp{thomas1990income}). For a continuous function $\kappa$ of the action profile, such as the normal type's mean action, let $\overline F_k(\gl,w)$ and $\underline F_k(\gl,w)$ be the largest and smallest expected totals of $\kappa$ over the next $k$ periods, conditional on the normal type, across equilibria at belief $\gl$ that give him continuation payoff $w$. Then $\overline F_0=\underline F_0=0$, and for $k\ge1$, $\overline F_k(\gl,\cdot)$ is the concave envelope of
\begin{align*}
w\mapsto\sup\{\kappa(\ga,\gb)\D+\bE_{y \sim (\ga,\gb)}[\overline F_{k-1}(\gl'_\D(y),\gamma(y))] \},
\end{align*}
where the supremum is over the choices above, with $\mathcal E_\D$ in place of the current intervals, that give him payoff $w$; $\underline F_k$ solves the same recursion with infima and convex envelopes. Across equilibria and histories at belief $\gl$, the prediction over the next $N$ periods therefore lies between $\inf_w\underline F_N(\gl,w)$ and $\sup_w\overline F_N(\gl,w)$ over $w\in\mathcal E_\D(\gl)$, and replacing $\mathcal E_\D$ with any iterate of the payoff recursion only widens this range.

To compute the investment intervals in \cref{tab:frequency-product}, we retain all investments that survive the payoff recursion and drop the requirement that subsequent play deliver the promised continuation payoff; this can only widen the intervals. Every step of the calculation also bounds its discretization and rounding errors, so the table reports valid bounds.\footnote{The replication files can be downloaded at \url{https://github.com/allenvong/reputation-with-frequent-actions}.}



\pagebreak

\addtocontents{toc}{\protect\setcounter{tocdepth}{1}}
\renewcommand\bibname{References}

\bibliographystyle{chicago}
\bibliography{references}

@book{folland1999real,
  author    = {Folland, Gerald B.},
  title     = {{Real Analysis: Modern Techniques and Their Applications}},
  edition   = {2},
  publisher = {Wiley},
  address   = {New York},
  year      = {1999}
}

@book{aliprantis2006infinite,
  author    = {Aliprantis, Charalambos D. and Border, Kim C.},
  title     = {{Infinite Dimensional Analysis: A Hitchhiker's Guide}},
  edition   = {3rd},
  publisher = {Springer},
  address   = {Berlin},
  year      = {2006},
  doi       = {10.1007/3-540-29587-9}
}

@book{billingsley1999convergence,
  author    = {Billingsley, Patrick},
  title     = {{Convergence of Probability Measures}},
  edition   = {Second},
  publisher = {Wiley},
  address   = {New York},
  year      = {1999}
}

@book{karatzas1991brownian,
  author    = {Karatzas, Ioannis and Shreve, Steven E.},
  title     = {{Brownian Motion and Stochastic Calculus}},
  edition   = {Second},
  series    = {Graduate Texts in Mathematics},
  volume    = {113},
  publisher = {Springer},
  address   = {New York},
  year      = {1991}
}

@article{ispany2010note,
  author  = {Isp{\'a}ny, M{\'a}rton and Pap, Gyula},
  title   = {{A Note on Weak Convergence of Random Step Processes}},
  journal = {Acta Mathematica Hungarica},
  year    = {2010},
  volume  = {126},
  number  = {4},
  pages   = {381--395},
  doi     = {10.1007/s10474-009-9099-5}
}

@article{li2021equilibrium,
  author  = {Li, Yingkai and Pei, Harry},
  title   = {{Equilibrium Behaviors in Repeated Games}},
  journal = {Journal of Economic Theory},
  year    = {2021},
  volume  = {193},
  pages   = {105222},
  doi     = {10.1016/j.jet.2021.105222}
}

@article{sugaya2023monitoring,
  author  = {Sugaya, Takuo and Wolitzky, Alexander},
  title   = {{Monitoring versus Discounting in Repeated Games}},
  journal = {Econometrica},
  year    = {2023},
  volume  = {91},
  number  = {5},
  pages   = {1727--1761},
  doi     = {10.3982/ECTA20206}
}

@article{fudenberg2009repeated,
  author  = {Fudenberg, Drew and Levine, David K.},
  title   = {{Repeated Games with Frequent Signals}},
  journal = {The Quarterly Journal of Economics},
  year    = {2009},
  volume  = {124},
  number  = {1},
  pages   = {233--265},
  doi     = {10.1162/qjec.2009.124.1.233}
}

@article{abreu1990toward,
  author  = {Abreu, Dilip and Pearce, David and Stacchetti, Ennio},
  title   = {{Toward a Theory of Discounted Repeated Games with Imperfect Monitoring}},
  journal = {Econometrica},
  year    = {1990},
  volume  = {58},
  number  = {5},
  pages   = {1041--1063}
}

@article{abreu1991information,
  author  = {Abreu, Dilip and Milgrom, Paul and Pearce, David},
  title   = {{Information and Timing in Repeated Partnerships}},
  journal = {Econometrica},
  year    = {1991},
  volume  = {59},
  number  = {6},
  pages   = {1713--1733}
}

@article{faingold2020reputation,
  author  = {Faingold, Eduardo},
  title   = {{Reputation and the Flow of Information in Repeated Games}},
  journal = {Econometrica},
  year    = {2020},
  volume  = {88},
  number  = {4},
  pages   = {1697--1723},
  doi     = {10.3982/ECTA11965}
}

@article{faingold2011reputation,
  author  = {Faingold, Eduardo and Sannikov, Yuliy},
  title   = {{Reputation in Continuous-Time Games}},
  journal = {Econometrica},
  year    = {2011},
  volume  = {79},
  number  = {3},
  pages   = {773--876},
  doi     = {10.3982/ECTA7377}
}

@article{fudenberg2007continuous,
  author  = {Fudenberg, Drew and Levine, David K.},
  title   = {{Continuous Time Limits of Repeated Games with Imperfect Public Monitoring}},
  journal = {Review of Economic Dynamics},
  year    = {2007},
  volume  = {10},
  number  = {2},
  pages   = {173--192},
  doi     = {10.1016/j.red.2007.02.002}
}

@article{sadzik2015agency,
  author  = {Sadzik, Tomasz and Stacchetti, Ennio},
  title   = {{Agency Models with Frequent Actions}},
  journal = {Econometrica},
  year    = {2015},
  volume  = {83},
  number  = {1},
  pages   = {193--237},
  doi     = {10.3982/ECTA10656}
}

@article{sannikov2010role,
  author  = {Sannikov, Yuliy and Skrzypacz, Andrzej},
  title   = {{The Role of Information in Repeated Games with Frequent Actions}},
  journal = {Econometrica},
  year    = {2010},
  volume  = {78},
  number  = {3},
  pages   = {847--882},
  doi     = {10.3982/ECTA6420}
}

@book{vandervaart1998asymptotic,
  author    = {van der Vaart, A. W.},
  title     = {Asymptotic Statistics},
  publisher = {Cambridge University Press},
  year      = {1998},
  series    = {Cambridge Series in Statistical and Probabilistic Mathematics},
  volume    = {3},
  doi       = {10.1017/CBO9780511802256}
}

@article{hellwig2002discrete,
  title={{Discrete-Time Approximations of the Holmstr{\"o}m-Milgrom Brownian-Motion Model of Intertemporal Incentive Provision}},
  author={Hellwig, Martin F and Schmidt, Klaus M},
  journal={Econometrica},
  volume={70},
  number={6},
  pages={2225--2264},
  year={2002},
  publisher={Wiley Online Library}
}

@article{sannikov2007impossibility,
title={{Impossibility of Collusion Under Imperfect Monitoring with Flexible Production}},
author={Sannikov, Yuliy and Skrzypacz, Andrzej},
journal={American Economic Review},
volume={97},
number={5},
pages={1794--1823},
year={2007},
publisher={American Economic Association}
}

@article{thomas1990income,
title={{Income Fluctuation and Asymmetric Information: An Example of a Repeated Principal-Agent Problem}},
author={Thomas, Jonathan and Worrall, Tim},
journal={Journal of Economic Theory},
volume={51},
number={2},
pages={367--390},
year={1990},
publisher={Elsevier}
}

@article{spear1987repeated,
title={{On Repeated Moral Hazard with Discounting}},
author={Spear, Stephen E and Srivastava, Sanjay},
journal={The Review of Economic Studies},
volume={54},
number={4},
pages={599--617},
year={1987},
publisher={Wiley-Blackwell}
}

@article{kreps1982reputation,
title={{Reputation and Imperfect Information}},
author={Kreps, David M and Wilson, Robert},
journal={Journal of Economic Theory},
volume={27},
number={2},
pages={253--279},
year={1982},
publisher={Elsevier}
}

@article{fudenberg1989reputation,
title={{Reputation and Equilibrium Selection in Games with a Patient Player}},
author={Fudenberg, Drew and Levine, David K},
journal={Econometrica},
pages={759--778},
volume={57},
number={4},
year={1989},
publisher={JSTOR}
}

@article{fudenberg1992maintaining,
title={{Maintaining a Reputation When Strategies Are Imperfectly Observed}},
author={Fudenberg, Drew and Levine, David K},
journal={The Review of Economic Studies},
volume={59},
number={3},
pages={561--579},
year={1992},
publisher={Wiley-Blackwell}
}

@article{milgrom1982predation,
title={{Predation, Reputation, and Entry Deterrence}},
author={Milgrom, Paul and Roberts, John},
journal={Journal of Economic Theory},
volume={27},
number={2},
pages={280--312},
year={1982},
publisher={Elsevier}
}

@article{kreps1982rational,
title={{Rational Cooperation in the Finitely Repeated Prisoners' Dilemma}},
author={Kreps, David M and Milgrom, Paul and Roberts, John and Wilson, Robert},
journal={Journal of Economic Theory},
volume={27},
number={2},
pages={245--252},
year={1982},
publisher={Elsevier}
}
\end{document}